\documentclass{article}

\usepackage{arxiv}
\usepackage[utf8]{inputenc}
\usepackage[T1]{fontenc}

\usepackage{url}
\usepackage{booktabs}
\usepackage{amsmath,amsthm,amsfonts,amssymb,bm}
\usepackage{mathtools}
\usepackage{nicefrac}
\usepackage{microtype}
\usepackage{graphicx}
\usepackage[authoryear]{natbib}
\usepackage[svgnames]{xcolor}
\usepackage{caption}
\usepackage{subcaption}
\usepackage{makecell}
\usepackage{placeins}
\usepackage{hyperref}
\usepackage{doi}
\allowdisplaybreaks[2]
\newcommand{\una}[1]{#1}

\DeclareMathOperator\rsMD{rsMD}

\theoremstyle{definition}
\newtheorem{defi}{Definition}[section]

\theoremstyle{plain}
\newtheorem{theo}[defi]{Theorem}
\newtheorem{lemma}[defi]{Lemma}
\newtheorem{prop}[defi]{Proposition}

\newtheorem{assumption}{Assumption}
\newtheorem{rem}[defi]{Remark}

\title{Mahalanobis distances for random surfaces with application to outlier detection and classification}
\renewcommand{\shorttitle}{Mahalanobis distances for random surfaces}
\author{%
  Leopold Micheler\qquad Marcus Mayrhofer\qquad Una Radojičić\qquad Peter Filzmoser\\[4pt]
  \normalfont Institute of Statistics and Mathematical Methods in Economics, TU Wien\\
  \normalfont Vienna, Austria%
}
\date{}

\hypersetup{
  colorlinks=true,
  citecolor=blue,
  linkcolor=DarkSlateGrey,
  urlcolor=DarkSlateGrey,
  pdftitle={Mahalanobis distances for random surfaces with application to outlier detection and classification},
  pdfauthor={Leopold Micheler, Marcus Mayrhofer, Una Radojičić, Peter Filzmoser},
  pdfkeywords={Functional data, Random surfaces, Matrix-variate data, Minimum covariance determinant, Outlier detection, Classification, Separability}
}
\begin{document}
\maketitle

\begin{abstract}
Random surfaces are observations that are functions of two continuous arguments, such as images, spectrograms, or fields over space and time. We propose a Mahalanobis distance for random surfaces, the truncated random-surface Mahalanobis distance (rsMD). Unlike the $L^2$ distance, it gives a departure along a direction of low variability more weight than an equally large departure along a direction of high variability. Such distances exist for curves but have not yet been developed for surfaces. To make the rsMD estimable in application with only a few observations, we assume a separable covariance. We show that the covariance of a surface is separable exactly when its basis coefficients have a Kronecker-structured covariance. As a result, the rsMD can be computed directly from these coefficient matrices, substantially reducing the computation time. With all basis directions retained, it coincides with the matrix Mahalanobis distance. This makes established matrix-variate methods available for random surfaces. In particular, it yields robust estimates through the matrix minimum covariance determinant estimator. We demonstrate the usefulness of the rsMD in two settings: outlier detection and classification of random surfaces.
\end{abstract}


\renewcommand{\figurename}{Fig.}

\section{Introduction}
\label{section:introduction}

In many applications, each observation is a function of two continuous arguments. These arguments may represent two spatial coordinates in an image, time and frequency in a spectrogram~\citep{pigoli2018acoustic}, or age and calendar year in a study of fertility rates~\citep{chen2017modelling}. We refer to such observations as \emph{random surfaces} and view them as random elements of $L^2(\mathcal S\times\mathcal T)$, where $\mathcal S$ and $\mathcal T$ are compact intervals in $\mathbb R$. In this paper, we propose a truncated Mahalanobis distance that quantifies differences between random surfaces relative to the variability of a reference population.

Random surfaces arise in both spatial statistics and functional data analysis (FDA), with different sampling frameworks. In spatial and spatio-temporal statistics, inference often relies on the dependence between measurements taken at many locations \emph{within} one or a few realizations of a random field~\citep{cressie2011spatotemporalreviewbook}. Related approaches address spatially correlated functional observations~\citep{menafoglio2017spatialreview,Genton2020review}. Here\una{,} we adopt the perspective of FDA and consider a sample $X_1,\ldots,X_n\in L^2(\mathcal S\times\mathcal T)$, where each surface constitutes a single observation. Inference then concerns the variation \emph{between} surfaces in the population~\citep{ramsay2005fda,hsing2015theoretical}.

Comparing a surface with a reference population is a central problem in both outlier detection and classification. In outlier detection, the aim is to identify surfaces that deviate substantially from the bulk of the observations. In classification, the aim is to determine which of several populations best describes a new surface. One approach to both problems is to rank observations according to their centrality using functional depth. Depth-based methods have been developed for outlier detection in samples of curves~\citep{Sun01012011,dai2018multivariate} and of surfaces and images~\citep{genton2014surface,rousseeuw2018directional}, as well as for classification~\citep{lopezpintado2006depth}.

A natural way to quantify the departure of a surface from the population mean is to use the $L^2$ distance. However, two surfaces at the same $L^2$ distance from the mean need not be equally unusual. A departure in a direction of low variability may be considerably more unusual than an equally large departure in a direction of high variability. Similarly, a small difference between two class means may be highly informative for classification if the within-class variability in that direction is small. The Mahalanobis distance accounts for this distinction by expressing each principal component score in units of its standard deviation~\citep{mahalanobis1936generalized}.

Several authors have extended the Mahalanobis distance to functional data defined on an interval~\citep{functionalMD,Berrendero2020OnMD,SecchiEtAl2013,ghiglietti2014statistical,ghiglietti2017statistical}. Robust versions have been studied by \citet{oguamalam2024minimum} and, for relative functional data, by \citet{oguamalam2026robust}. For multivariate functional data, Mahalanobis-type distances have been used for clustering by \citet{MartinoEtAl2019} and for outlier detection by \citet{MayrhoferFDA2026}. \una{However, {to the best of our knowledge}, Mahalanobis-type distances have not yet been developed for surface-valued observations.}

Building on the approach of \citet{functionalMD}, we define the \emph{truncated random-surface Mahalanobis distance} (rsMD) as the Euclidean distance between the vectors of retained standardized principal component scores of two surfaces. The rsMD is a semi-distance on $L^2(\mathcal S\times\mathcal T)$, since distinct surfaces can have identical scores in all retained directions. It is invariant under a common rescaling of the surface values.

A particular challenge in extending the Mahalanobis distance to random surfaces lies in estimating their covariance structure. For surfaces observed on a $p\times q$ grid, an unrestricted covariance matrix has $pq(pq+1)/2$ free parameters, while the number of available surfaces is often small compared with $pq$. \una{For the global wind fields in Section~\ref{subsec:winddata}, for instance, this is about $4.2\times10^{8}$ parameters for $50$ surfaces.} To reduce this complexity, we exploit the two-dimensional structure of the observations by adopting a separable covariance model. Under separability, the covariance kernel factors into a product of two covariance kernels, one for each coordinate. This assumption has been used in the analysis of random surfaces~\citep{pigoli2018acoustic}, and several authors have developed procedures for testing it~\citep{aston2017tests,constantinou2017testing,bagchi2020test}.

Under separability, we establish a connection between the functional and matrix-variate settings that simplifies the computation of the rsMD and can substantially reduce computation time. This connection also allows us to draw on existing methods for matrix-variate data. \una{This is particularly useful for outlier detection, since Mahalanobis-type distances rely on the estimates of the mean and covariance, and outlying surfaces can {distort these} estimates and thereby mask themselves.} {We therefore} obtain a robust estimate of the rsMD using the matrix minimum covariance determinant (MMCD) estimator of \citet{mmcd}.

\una{The rest of the paper is organized as follows. Section~\ref{sec:RS} introduces the rsMD, establishes its basic properties, and derives its form under separability. Section~\ref{sec:estimation} develops the tensor-product basis representation, establishes the connection with matrix-variate distributions and distances, and discusses robust estimation and the effects of covariance misspecification. Sections~\ref{sec:outlier_det} and~\ref{sec:classification} apply the rsMD to outlier detection and classification, respectively. Section~\ref{sec:conclusion} discusses the findings and directions for future research. {Additional preliminary results on random surfaces and the proofs are given in Appendices~\ref{sec:supp_preliminaries} and~\ref{sec:supp_proofs}, respectively.}}

\section{Notion of Mahalanobis distance for random surfaces}\label{sec:RS}

Let $\mathcal H := L^2(\mathcal S\times\mathcal T)$ denote the Hilbert space of
square-integrable functions on $\mathcal S\times\mathcal T$, with
inner product $\displaystyle\langle f,g\rangle=\int_{\mathcal S}\int_{\mathcal T}f(s,t)g(s,t)\,\mathrm dt\,\mathrm ds,$ for $f,g\in\mathcal H,$ and norm $\|f\|=\sqrt{\langle f,f\rangle}$.
Throughout, $X$ denotes a jointly measurable random surface with finite pointwise second moments and $\mathbb E\|X\|_{\mathcal H}^2<\infty$, with mean function
$\mu:\mathcal S\times\mathcal T\to\mathbb{R}$, $\mu(s,t)=\mathbb E\{X(s,t)\}.$ The covariance operator $\mathcal K:\mathcal H\to\mathcal H$ of $X$ is defined by
$\mathcal K f =\mathbb E\big[\langle X-\mu,f\rangle (X-\mu)\big],$ for $f\in\mathcal H.$ Equivalently, $\mathcal K$ is the integral operator associated with the covariance kernel $\kappa:(\mathcal S\times\mathcal T)\times(\mathcal S\times\mathcal T)\to\mathbb{R},$ $\kappa\{(s,t),(s',t')\}=\operatorname{Cov}\{X(s,t),X(s',t')\},$
so that $\displaystyle(\mathcal K f)(s,t)=\langle \kappa((s,t),\cdot),\,f\rangle=\int_{\mathcal S}\int_{\mathcal T}\kappa\{(s,t),(s',t')\}f(s',t')\,\mathrm dt'\,\mathrm ds'.$ We write $X\sim\mathcal{RS}(\mu,\kappa)$ for a random surface $X$ with mean $\mu$ and covariance kernel $\kappa$. For point evaluations we use a mean-square continuous version of $X$, as in Appendix~\ref{sec:supp_preliminaries}. Its covariance kernel is continuous. Following \citet{adlerTaylor2007}, we call $X$ Gaussian if the vector $\bigl(X(s_1,t_1),\ldots,X(s_r,t_r)\bigr)$ is multivariate normal for every $r\geq1$ and every choice of locations. The locations may be irregular and the covariance matrix may be singular.

Let $(\pi_k,\eta_k)$ range over the positive eigenpairs of $\mathcal K$, with eigenvalues counted with multiplicity and arranged in nonincreasing order.
We take the eigenfunctions $\eta_k$ to be orthonormal. For finite-rank covariance operators, spectral sums stop at the last positive eigenvalue and we set subsequent eigenvalues to zero. The Karhunen--Loève representation, with convergence in $L^2(\Omega;\mathcal H)$, gives
\begin{equation}
    X(s,t)
    =
    \mu(s,t)
    +
    \sum_{k=1}^{\infty}\beta_k\eta_k(s,t),
    \qquad
    \beta_k=\langle X-\mu,\eta_k\rangle,
    \label{eq:KHL}
\end{equation}
where the scores $\beta_k$ are
uncorrelated, with $\mathbb E(\beta_k)=0$ and $\operatorname{Var}(\beta_k)=\pi_k$
(see, e.g., \citet{daw2022overview}). $\pi_m>\pi_{m+1}$ is assumed when truncating the sum in \eqref{eq:KHL} to uniquely determine the retained subspace $\operatorname{span}\{\eta_1,\ldots,\eta_m\}$ of the covariance operator $\mathcal K$.
The spectral truncation
\begin{equation}\label{eq:bestrkapprox}
    X^{(m)}(s,t)=\mu(s,t) + \sum_{k=1}^{m}\beta_k\eta_k(s,t)
\end{equation}
minimizes the mean squared $\mathcal H$-norm of the error among approximations whose covariance operator has rank at most $m$.

In the standard, multivariate setting for a random vector $\bm x\in\mathbb R^p$ with mean
$\bm\mu$ and positive definite covariance matrix $\bm\Sigma$,
the squared Mahalanobis distance is $({\bm x} -\bm\mu)^\prime\bm\Sigma^{-1}({\bm x} -\bm\mu)
    =\sum_{k=1}^p\frac{z_k^2}{\lambda_k},$
where $(\lambda_k,{\bm v}_k)$ are the eigenpairs, with orthonormal eigenvectors, of $\bm\Sigma$ and $z_k={\bm v}_k^\prime({\bm x}-\bm\mu)$
are the principal component scores \citep{mahalanobis1936generalized}. The score $z_k$ is the scalar projection of the centered vector $({\bm x}-\bm\mu)$ onto the eigenvector ${\bm v}_k$. Since $z_k$ has variance $\lambda_k$, dividing it by $\sqrt{\lambda_k}$ gives the standardized score. Its squared contribution is $z_k^2/\lambda_k$. The squared distance is the sum of all $p$ squared whitened components. Truncating the sum after $m \leq p$ terms omits the last $p - m$ eigendirections. For a random surface, $\mathcal K$ is compact. If it has infinite rank, the analogous sum over all positive eigenvalues diverges almost surely when $X$ is Gaussian
\citep{functionalMD,Berrendero2020OnMD}.
Following \citet{functionalMD}, we therefore truncate the sum.

\begin{defi}
\label{defi:fMD}\label{eq:fctMD}
For $f,g\in\mathcal H$ and a global truncation level $m\in\mathbb N$,
the squared \emph{truncated random-surface Mahalanobis
distance} (rsMD) with respect to $\kappa$ is
$$
    \rsMD^2(f,g|\kappa,m)
    =\sum_{k=1}^{m}
      \frac{\langle f-g,\eta_k\rangle^2}{\pi_k}.
$$
For $X\sim\mathcal{RS}(\mu,\kappa)$, we write $\displaystyle    \rsMD^2(X|m)
    :=\rsMD^2(X,\mu|\kappa,m)
    =\sum_{k=1}^{m}\frac{\beta_k^2}{\pi_k}.$
\end{defi}

Assuming $\pi_k>0$, define the truncated inverse operator
$\displaystyle\mathcal K_m^{-1}:\mathcal{H}\to\mathcal{H},$ with $ \mathcal K_m^{-1}f=\sum_{k=1}^{m}\frac{\langle f,\eta_k\rangle}{\pi_k}\eta_k.$
Thus $\rsMD^2(f,g|\kappa,m)=\langle f-g,\mathcal K_m^{-1}(f-g)\rangle=\|f-g\|_{\mathcal K_m^+}^2$, where $\|\cdot\|_{\mathcal K_m^+}$ is the
seminorm induced by $\mathcal K_m^+$. This seminorm is absolutely homogeneous and satisfies the triangle inequality. It vanishes when $f-g$ is orthogonal to $\operatorname{span}\{\eta_1,\ldots,\eta_m\}$, even if $f\neq g$. The spectral truncation within the distance itself also implies that rsMD remains unchanged if we project the random surface onto lower dimensional space, as long it is within the span of the retained components. The following lemma formalizes this. 

\begin{lemma}\label{lemma:truncation}
Let $X\sim\mathcal{RS}(\mu,\kappa)$, and let $X^{(m)}$ be defined by \eqref{eq:bestrkapprox}. Then
$\rsMD^2(X|l)=\rsMD^2(X^{(m)}|l)$ for any $1\leq l\leq m$.
\end{lemma}

Furthermore, if $X$ is Gaussian RS, the standardized scores $\beta_k/\sqrt{\pi_k}$ are independent standard normal variables.

\begin{lemma}\label{lemma:fmd_distribution}
Let $X\sim\mathcal{RS}(\mu,\kappa)$ be Gaussian. For each fixed global truncation level $m$, the population distance in Definition~\ref{defi:fMD} satisfies $\rsMD^2(X|m)\sim\chi^2_m$.
\end{lemma}

In practice, the eigenpairs of $(\pi_k,\eta_k)$ must be estimated, often from small number of observed surfaces. Thus, some form of regularization in the covariance estimation is often necessary. As discussed in Section~\ref{section:introduction}, we thus use a common strategy in random surface modeling and adopt 
a separable covariance as a working model, reducing the number of parameters considerably and respecting the two-dimensional structure of the data \citep{aston2017tests,pigoli2018acoustic}.

\subsection{Separable covariance} \label{subsec:sepRS}

The covariance of $X\sim\mathcal{RS}(\mu,\kappa)$ is
\emph{separable} if
\begin{equation}
    \kappa\{(s,t),(s',t')\}
    =\kappa_1(s,s')\kappa_2(t,t'),
    \qquad
    s,s'\in\mathcal S,\quad t,t'\in\mathcal T,
    \label{eq:separable}
\end{equation}
where $\kappa_1$ and $\kappa_2$ are covariance kernels on
$\mathcal S$ and $\mathcal T$, respectively.
Equivalently, we write $\mathcal K=\mathcal K_1\otimes\mathcal K_2$, where $\mathcal K_1$ and $\mathcal K_2$ are the integral
operators associated with these kernels. Here, $\otimes$ denotes the tensor product: $(\mathcal K_1\otimes\mathcal K_2)(f\otimes g)
    =(\mathcal K_1f)\otimes(\mathcal K_2g),$ $(f\otimes g)(s,t)=f(s)g(t).$ We write $X\sim\mathcal{RS}(\mu,\kappa_1,\kappa_2)$.

For nonzero covariance, the factors are identifiable up to reciprocal scaling.
The pair $(c\kappa_1,c^{-1}\kappa_2)$ gives the same covariance for every $c>0$. A normalization such
as $\int_{\mathcal S}\kappa_1(s,s)\,\mathrm ds=1$ fixes the scale of the factors and leaves the distance unchanged.

Under separability, the eigenfunctions of $\mathcal K$
can be constructed from covariance operators on the
two marginal domains. Let $(\lambda_i,\xi_i)$ and $(\gamma_j,\zeta_j)$, $i,j\geq 1$, denote the eigenpairs corresponding to the positive eigenvalues of $\mathcal K_1$ and $\mathcal K_2$, respectively, with orthonormal eigenfunctions and eigenvalues in nonincreasing order. Then the positive eigenvalues of $\mathcal K$ are the products $\lambda_i\gamma_j$, counted with multiplicity. The functions $\xi_i\otimes\zeta_j$ form an orthonormal basis of $\overline{\operatorname{ran}(\mathcal K)}$ \citep{aston2017tests}. The marginal eigendecompositions yield a rectangular truncation of the distance. For integers $m_1,m_2\geq 1$ with $\lambda_{m_1}\gamma_{m_2}>0$, define
\begin{equation}\label{eq:fctMDrs}
    \rsMD^2(X|m_1,m_2)=\sum_{i=1}^{m_1}\sum_{j=1}^{m_2}
    \frac{\langle X-\mu,\xi_i\otimes\zeta_j\rangle^2}
         {\lambda_i\gamma_j}.
\end{equation}
This rectangular truncation retains all products of the
selected marginal eigenfunctions.
At a global truncation level $m=m_1m_2$, the rectangular and globally ordered distances with the same center and covariance agree for every surface exactly when the rectangle contains the $m$ largest product eigenvalues. In that case both distances use the same subspace and the same inverse covariance on it. If the subspaces differ, their orthogonal complements differ, so the two distances vanish on different sets of centered surfaces. For a Gaussian surface, the standardized scores in any fixed rectangle are independent standard normal variables. Thus $\rsMD^2(X|m_1,m_2)\sim\chi^2_{m_1m_2}$ by \eqref{eq:fctMDrs}.

\section{Tensor-product basis representation}
\label{sec:estimation}
To obtain a functional representation from grid observations, we approximate $X_i$ by a weighted sum of products $\varphi_k(s)\psi_{l}(t)$, using a separate basis for each coordinate. The coefficient matrix $\mathbf{A}_i$ determines the fitted surface at every point of $\mathcal S\times\mathcal T$. We use these matrices to estimate the mean and covariance robustly.

Let $X_1,\dots,X_n$ be independent realizations of $X\sim\mathcal{RS}(\mu,\kappa)$ observed on the rectangular
grid $\{(s_{a},t_{b}):\,s_1<\cdots<s_p\in\mathcal{S},\,t_1<\cdots<t_q\in\mathcal{T}\}$. The observations are matrices ${\bm X}_i=[X_i(s_a,t_b)]_{a,b}\in\mathbb R^{p\times q}$, $i=1,\dots,n$. Let $\bm\varphi=(\varphi_1,\ldots,\varphi_{M_1})'$ and
$\bm\psi=(\psi_1,\ldots,\psi_{M_2})'$ be vectors of fixed, linearly independent basis functions
in $L^2(\mathcal{S})$ and $L^2(\mathcal{T})$, respectively, with positive definite Gram matrices ${\bm W}_\varphi=\int_\mathcal{S}\bm\varphi(s)\bm\varphi(s)'\mathrm{d}s$ and ${\bm W}_\psi=\int_\mathcal{T}\bm\psi(t)\bm\psi(t)'\mathrm{d}t$. We approximate $X_i$ in the tensor-product basis by
\begin{equation}   \label{eq:basisrep}
    \tilde X_i(s,t)= \sum_{{k=1}}^{M_{{1}}}\sum_{{l=1}}^{M_2}a_{kl}^{(i)}\varphi_k(s)\psi_{l}(t)
    =\bm\varphi(s)'\bm A_i\bm\psi(t),
    \quad
    \bm A_i=[a_{kl}^{(i)}]\in\mathbb R^{M_1\times M_2},\quad i=1,\dots,n.
\end{equation}
In the applications we use B-spline bases and, for periodic coordinates, Fourier bases.
With fixed bases, all randomness in $\tilde X_i$ comes from the coefficient matrix $\bm A_i$. The rank of $\tilde X_i$ is therefore at most $M=M_1M_2$.
The following theorem expresses the mean and characterizes separability of $\tilde X_i$ in terms of the coefficient matrix. Throughout, $\operatorname{vec}$ stacks the columns of a matrix.

\begin{theo}
\label{BigTheoremRS}
Let $X=\bm\varphi'\bm A\bm\psi\sim\mathcal{RS}(\mu,\kappa)$, where
$\mathbb E\|\bm A\|_F^2<\infty$ and
$\operatorname{Cov}\{\operatorname{vec}(\bm A)\}$
is nonsingular. Then:
\begin{enumerate}
\item[(i)] $\mu(s,t)=\bm\varphi(s)'\bm M_{\bm A}\bm\psi(t),$ where $\bm M_{\bm A}=\mathbb E(\bm A).$
\item[(ii)] The covariance $\kappa$ is separable if and only if $\operatorname{Cov}\{\operatorname{vec}(\bm A)\}
    =\bm\Sigma^{\rm col}\otimes\bm\Sigma^{\rm row},$ 
for symmetric positive definite matrices
$\bm\Sigma^{\rm row}\in\mathbb R^{M_1\times M_1}$
and
$\bm\Sigma^{\rm col}\in\mathbb R^{M_2\times M_2}$. 
In this case, $\kappa\{(s,t),(s',t')\}=\kappa_1(s,s')\kappa_2(t,t')$ with $\kappa_1(s,s')=\bm\varphi(s)'\bm\Sigma^{\rm row}\bm\varphi(s')$ and $\kappa_2(t,t')=\bm\psi(t)'\bm\Sigma^{\rm col}\bm\psi(t')$, up to reciprocal rescaling. Their integral operators have ranks $M_1$ and $M_2$, respectively.
\item[(iii)]
$X$ is a Gaussian random surface with separable covariance if and only if
$\bm A\sim\mathcal{MN}_{M_1\times M_2}(\bm M_{\bm A},\bm\Sigma^{\rm row},\bm\Sigma^{\rm col})$ has matrix-normal distribution, i.e.  $\operatorname{vec}(\bm A)\sim\mathcal N(
        \operatorname{vec}(\bm M_{\bm A}),
        \bm\Sigma^{\rm col}\otimes\bm\Sigma^{\rm row})$.
\end{enumerate}
\end{theo}

\begin{rem}
\label{rem:marginal}
The tensor-product representation in \eqref{eq:basisrep} allows a general coefficient covariance.
Separability imposes the restriction in Theorem~\ref{BigTheoremRS}(ii). A data-driven
choice of basis uses the eigenfunctions of the marginal covariance operators
with kernels $\int_{\mathcal T}\kappa\{(s,t),(s',t)\}\,\mathrm dt$ and $\int_{\mathcal S}\kappa\{(s,t),(s,t')\}\,\mathrm ds$, as in the product FPCA of \citet{chen2017modelling}. Under separability, their
products are eigenfunctions of $\mathcal K$. The marginal eigenfunctions also satisfy
an optimality property under general covariance. The leading $m_1$ eigenfunctions
of the operator with kernel $\int_{\mathcal T}\kappa\{(s,t),(s',t)\}\,\mathrm dt$ span an $m_1$-dimensional subspace of $L^2(\mathcal S)$ that
minimizes the expected squared projection error of the centered curves,
averaged over $t$. The analogous result holds for the second domain {\citep[see][]{chen2017modelling}}.
\end{rem}

For a coefficient matrix ${\bm A}\in\mathbb R^{M_1\times M_2}$ with mean $\bm M_{\bm A}$ and covariance $\bm\Sigma^{\rm col}\otimes\bm\Sigma^{\rm row}$, write $\bm\Delta=\bm A-\bm M_{\bm A}$ for its centered version. Its squared matrix Mahalanobis distance~\citep{mmcd} is
\begin{equation}    \label{eq:mmd}
    \operatorname{MMD}^2(\bm A)=\operatorname{tr}\{
        (\bm\Sigma^{\rm col})^{-1}         \bm\Delta'
        (\bm\Sigma^{\rm row})^{-1}        \bm\Delta\}.
\end{equation}

The following result relates the matrix distance to the functional
distance of the corresponding surface under separability. Part~(iii) uses the following condition on the marginal eigenspaces.

\begin{assumption}
\label{ass:span2}
Let $X\sim\mathcal{RS}(\mu,\kappa_1,\kappa_2)$.
For $m_1\leq M_1$ and $m_2\leq M_2$, assume that
$\lambda_{m_1}>\lambda_{m_1+1}$,
$\gamma_{m_2}>\gamma_{m_2+1}$, and
$$
    \operatorname{span}\{\xi_1,\ldots,\xi_{m_1}\}
    \subseteq\operatorname{span}(\bm\varphi),\qquad
    \operatorname{span}\{\zeta_1,\ldots,\zeta_{m_2}\}
    \subseteq\operatorname{span}(\bm\psi).
$$
\end{assumption}

\begin{theo}
\label{BigTheoremRS2}
Let $\tilde X=\bm\varphi'\bm A\bm\psi$, with the bases and Gram matrices defined in Section~\ref{sec:estimation} and suppose $\mathbb E\|\bm A\|_F^2<\infty$. For parts~(i) and~(ii), assume
$\operatorname{Cov}\{\operatorname{vec}(\bm A)\}
 =\bm\Sigma^{\rm col}\otimes\bm\Sigma^{\rm row}$ with positive definite factors.
Write $\bm\Delta=\bm A-\mathbb E(\bm A)$ and $\tilde\mu=\mathbb E(\tilde X)$. For these two parts, let $(\tilde\lambda_i,\bm b_i)$ and
$(\tilde\gamma_j,\bm c_j)$ be the eigenpairs of
$\bm\Sigma^{\rm row}\bm W_\varphi$ and
$\bm\Sigma^{\rm col}\bm W_\psi$, respectively,
ordered by decreasing eigenvalues and normalized so that
$$
    \bm b_i'\bm W_\varphi\bm b_{i'}=\delta_{ii'},
    \qquad
    \bm c_j'\bm W_\psi\bm c_{j'}=\delta_{jj'}.
$$
For $1\leq m_1\leq M_1$ and $1\leq m_2\leq M_2$,
the following hold.
\begin{enumerate}
\item[(i)] The rectangularly truncated  distance \eqref{eq:fctMDrs} of $\tilde X$ is
\begin{equation}
   \rsMD^2(\tilde X|m_1,m_2)
    =
    \left\|
        \bm\Lambda_{m_1}^{-1/2}
        \bm B_{m_1}'\bm W_\varphi
        \bm\Delta
        \bm W_\psi\bm C_{m_2}
        \bm\Gamma_{m_2}^{-1/2}
    \right\|_F^2,
\end{equation}
where $\bm B_{m_1}=(\bm b_1,\ldots,\bm b_{m_1})$, $
    \bm\Lambda_{m_1} =\operatorname{diag}(\tilde\lambda_1,\ldots,
                          \tilde\lambda_{m_1}),$ $\bm C_{m_2}=(\bm c_1,\ldots,\bm c_{m_2})$, and $\bm\Gamma_{m_2}=\operatorname{diag}(\tilde\gamma_1,\ldots,
                          \tilde\gamma_{m_2}).$
\item[(ii)]
At full truncation, $\displaystyle\rsMD^2(\tilde X|M_1,M_2)
    =
    \operatorname{tr}\big\{
        (\bm\Sigma^{\rm col})^{-1}
        \bm\Delta'
        (\bm\Sigma^{\rm row})^{-1}
        \bm\Delta
    \big\}
    =\operatorname{MMD}^2(\bm A).$

\item[(iii)]
Let $X$ satisfy Assumption~\ref{ass:span2} at $(m_1,m_2)$ and let $\tilde X$ be its orthogonal projection onto $\operatorname{span}(\bm\varphi)\otimes\operatorname{span}(\bm\psi)$. Then
\[
  \rsMD^2(X|m_1,m_2)=\rsMD^2(\tilde X|m_1,m_2)
  \qquad\text{almost surely}.
\]
Each distance uses the mean and covariance of its own process.
\end{enumerate}
\end{theo}
Parts~(i) and~(ii) of Theorem~\ref{BigTheoremRS2} express the rsMD in terms of the tensor-product coefficients. Estimating $\rsMD$ requires estimates of $\bm M_{\bm A}$, $\bm\Sigma^{\rm row}$ and $\bm\Sigma^{\rm col}$. These determine the distance without direct estimation of $\kappa$ or the eigenfunctions of $\mathcal K$. In part~(ii), the Gram matrices cancel, and the matrix Mahalanobis
distance of the coefficients equals the $\rsMD$ of the fitted surface when all basis directions are retained. The basis dimensions $(M_1,M_2)$ then determine the truncation level. Reducing either marginal truncation level omits every product involving a discarded direction in that margin. For a fixed direction in the other margin, a smaller positive marginal eigenvalue gives a larger inverse weight.
Under Assumption~\ref{ass:span2}, the projection in part~(iii) preserves every retained product score and its variance $\lambda_i\gamma_j$. Lemma~\ref{lemma:fMD_equality} gives the corresponding result for a global truncation under general covariance. 
In practice, we fit each surface by least squares on the observation grid and use the rsMD of the fitted surface to approximate that of the underlying surface.

Since $\mathrm{tr}(\tilde{\mathcal K})=\sum_{i,j}\tilde\lambda_i\tilde\gamma_j$ for the covariance operator $\tilde{\mathcal K}$ of $\tilde X$, the rectangular truncation retains the fraction
$\displaystyle 
    \frac{\sum_{i\leq m_1}\tilde\lambda_i}{\sum_{i\leq M_1}\tilde\lambda_i}\cdot
    \frac{\sum_{j\leq m_2}\tilde\gamma_j}{\sum_{j\leq M_2}\tilde\gamma_j}
$
of the total variance of $\tilde X$, the product of the two marginal fractions. %

\subsection{Robust estimation}
\label{subsec:mmcd}

By Theorem~\ref{BigTheoremRS2}, estimating $\rsMD$ amounts to estimating $\bm M_{\bm A}$, $\bm\Sigma^{\rm row}$ and $\bm\Sigma^{\rm col}$ from $\bm A_1,\ldots,\bm A_n\in\mathbb{R}^{M_1\times M_2}$.
The matrix maximum likelihood estimator (MMLE) maximizes the Gaussian likelihood over Kronecker-structured covariances. The flip-flop algorithm of \citet{Dutilleul1999} computes this estimator.
A nonsingular estimate is possible even when $M=M_1M_2>n$. \citet{drton2021existence} give conditions for existence and uniqueness of the fitted Kronecker covariance.

Outliers can inflate the MMLE covariance estimates and mask their own outlyingness. We use the matrix minimum covariance determinant (MMCD) estimator of \citet{mmcd}, the matrix-variate version of the minimum covariance determinant estimator
\citep{MCDorg2,MCD}. The raw MMCD selects a subset of $h$ coefficient matrices that minimizes the determinant of the fitted Kronecker covariance and uses the Gaussian ML fit on that subset. For independent, identically distributed coefficient matrices with a joint density for their entries, \citet{mmcd} gives the sufficient size conditions $n/2\leq h\leq n$ and $h\geq\lfloor M_1/M_2+M_2/M_1\rfloor+2$ for almost-sure existence of the nonsingular subset fits. Trimming uses $h<n$. Under a matrix-elliptical model, consistency of the MMCD covariance product requires the distribution-specific scale adjustment described by \citet{mmcd}. We use the consistency-corrected, reweighted estimator implemented in \texttt{robustmatrix} \citep{robustmatrixpackage}.
\citet{mmcd} describe the robustness properties of the MMCD. Substituting its estimates into Theorem~\ref{BigTheoremRS} yields robust estimates of the mean function and of the covariance factors $\kappa_1$ and $\kappa_2$, the latter up to reciprocal scaling.

Substitution into Theorem~\ref{BigTheoremRS2} gives the robust squared distances
$$
\hat D_i^2= \Big\|
        \hat{\bm\Lambda}_{m_1}^{-1/2}
        \hat{\bm B}_{m_1}'\bm W_\varphi
        \hat{\bm\Delta}_i
        \bm W_\psi\hat{\bm C}_{m_2}
        \hat{\bm\Gamma}_{m_2}^{-1/2}
    \Big\|_F^2,
    \qquad
    \hat{\bm\Delta}_i=\bm A_i-\hat{\bm M}_{\bm A},
$$
where $(\hat{\bm\Lambda}, \hat{\bm B})$ and $(\hat{\bm\Gamma}, \hat{\bm C})$ are the eigenpairs of $\hat{\bm\Sigma}^{\rm row}\bm W_\varphi$ and $\hat{\bm\Sigma}^{\rm col}\bm W_\psi$, respectively, as in Theorem~\ref{BigTheoremRS2}.

\una{If the smoothed surface is Gaussian with separable covariance, its squared distance follows the $\chi^2_{m_1m_2}$ distribution for fixed truncation levels and known parameters. In practice, the mean, eigenvalues, and eigenfunctions are estimated, and the truncation levels may be chosen from the same sample. Both can change the reference distribution. For robust distances, $\chi^2$ cutoffs also tend to flag too many regular observations \citep{hardin2005distribution}. Thus, for exploratory flagging, we use the third quartile of the {robust distances $\hat D_i$} plus $1.5$ times their interquartile range~\citep{tukey1977exploratory}.}

\subsection{Separability misspecification}
\label{subsec:misspec}
With $d=M_1M_2$ coefficients, an unstructured positive definite covariance has $d(d+1)/2$ free parameters. A Kronecker covariance has $M_1(M_1+1)/2+M_2(M_2+1)/2-1$, accounting for the reciprocal scaling of the factors. This reduction motivates the working model when the number of surfaces is small \citep{MayrhoferFDA2026}. By Theorem~\ref{BigTheoremRS}(ii), the model is exact for a fitted surface with nonsingular coefficient covariance precisely when the surface covariance is separable. The following proposition considers the squared distance with all $d$ coefficients retained, centered at the true mean and weighted by a population Kronecker approximation.

\begin{prop}
\label{prop:misspec}
Let $\operatorname{vec}(\bm A)$ have mean
$\operatorname{vec}(\bm M_{\bm A})$ and positive
definite covariance $\bm\Sigma$.
Let $\tilde{\bm\Sigma}$ {be a minimizer of} $\bm {S}\mapsto\log\det\bm S
    +\operatorname{tr}(\bm S^{-1}\bm\Sigma)$ 
over matrices $\bm S=\bm C\otimes\bm R$, where
$\bm R\in\mathbb R^{M_1\times M_1}$ and
$\bm C\in\mathbb R^{M_2\times M_2}$
are symmetric positive definite.
For $\bm\Delta=\bm A-\bm M_{\bm A}$, define
$\tilde D^2
    =
    \operatorname{vec}(\bm\Delta)'
    \tilde{\bm\Sigma}^{-1}
    \operatorname{vec}(\bm\Delta).$
Then:
\begin{enumerate}
\item[(i)]
$\mathbb E(\tilde D^2)=M_1M_2$.

\item[(ii)]
If $\operatorname{vec}(\bm A)$ is Gaussian, then $\tilde D^2
    \sim
    \sum_{k=1}^{M_1M_2}\nu_kZ_k^2,$
where the $Z_k$ are independent standard normal
variables and the $\nu_k$ are the eigenvalues of
$\tilde{\bm\Sigma}^{-1/2}
 \bm\Sigma
 \tilde{\bm\Sigma}^{-1/2}$. In that case, $\operatorname{Var}(\tilde D^2)
    =2M_1M_2+2\sum_k(\nu_k-1)^2\geq 2M_1M_2,$ with equality if and only if
$\bm\Sigma=\tilde{\bm\Sigma}$.
\end{enumerate}
\end{prop}

The criterion in Proposition~\ref{prop:misspec} is the expected Gaussian negative log-likelihood up to an additive constant and a positive factor. Thus $\tilde{\bm\Sigma}$ is a population Gaussian likelihood fit, and part~(i) gives $\mathbb E(\tilde D^2)=d$ even under misspecification. At a nonsingular, unrescaled sample MMLE, the average full squared distance of the observations used in the fit is likewise $d$. For the unscaled raw MMCD this identity holds on its selected $h$-subset. Multiplying its fitted Kronecker covariance by $c>0$ changes that subset average to $d/c$ with the same center. Reweighting changes the fitted sample or its weights, so the raw-subset identity does not provide a calibration for the final robust distances.

Under Gaussianity and misspecification, part~(ii) gives $\operatorname{Var}(\tilde D^2)>2d$.

\begin{rem}
\label{rem:rankone}
Projection onto a tensor-product direction can
preserve the distance even when the surface
changes. Let $X=a\eta$ be a rank-one surface with $\|\eta\|=1$,
$\mathbb E(a)=0$ and
$\operatorname{Var}(a)=\sigma^2>0$.
For a tensor-product function of unit norm
$\omega=\xi\otimes\zeta$, suppose that
$c=\langle\eta,\omega\rangle\neq0$.
The projection $Y=\langle X,\omega\rangle \omega=ac\,\omega$
has separable covariance, and $\displaystyle\rsMD^2(Y|1)
    =\frac{(ac)^2}{c^2\sigma^2}
    =\frac{a^2}{\sigma^2}
    =\rsMD^2(X|1).$ Each distance uses the covariance of its own process. The projection retains the same single random coefficient up to scale, which cancels upon
standardization. The distance is therefore
preserved even when $\eta$ is not a product function.
\end{rem}

\section{Outlier detection}\label{sec:outlier_det}

\una{Outlier detection is one of the main uses of Mahalanobis-type distances \citep{rousseeuwdDDplot}, and the robust distance of Section~\ref{subsec:mmcd} directly yields such a procedure. We work within the contamination model of \citet{huber1964robust}. The regular surfaces follow a distribution $G$, which we take to be $\mathcal{RS}(\mu,\kappa_1,\kappa_2)$. We assume that $X_1,\ldots,X_n$ are independent with distribution
\begin{equation*}
    F_\varepsilon=(1-\varepsilon)\,G+\varepsilon\,H,\qquad 0\leq\varepsilon<1/2,
    \label{eq:huber}
\end{equation*}
where no assumption is made on the distribution $H$. A surface is regarded as outlying if its distance $D_i={\rsMD(X_i|m_1,m_2)}$\,{, computed as in \eqref{eq:fctMDrs} with the mean and covariance of $G$,} exceeds a cutoff, given below. In practice, we replace unknown parameters $\mu$ and $\kappa$ by the corresponding robust estimates, which yields $\hat D_i$.} 

\una{As the outlying surfaces can inflate a non-robust covariance estimate and thereby mask themselves, to estimate $D_i$, we estimate $\mu$, $\kappa_1$ and $\kappa_2$ robustly, using the reweighted matrix minimum covariance determinant (MMCD) estimator of \citet{mmcd}, see Section~\ref{subsec:mmcd}. The raw MMCD estimate is the maximum likelihood estimate based on the $h=\lceil\alpha n\rceil$ surfaces whose estimated covariance has the smallest determinant. We take $\alpha=0.5$, which gives the highest breakdown point. Thus, up to about half of the sample can be outlying. In a reweighting step, the estimate is recomputed across all surfaces with a small raw distance, thereby improving efficiency {\citep{mmcd}}. The robust estimates of $\kappa_1$ and $\kappa_2$ give robustly estimated eigenvalues and eigenfunctions. We take $m_1$ and $m_2$ as the smallest numbers of components that explain at least $99\%$ of the estimated variance in each direction. Plugging the estimates into \eqref{eq:fctMDrs} yields $\hat D_i$. In $\hat D_i$, each squared score of the centered surface along a retained product eigenfunction is divided by its estimated variance. Thus, a given departure contributes more in a direction that varies little across the sample. This is the main difference from the usual $L^2$ distance.}

For a given fit, let $Q_1$ and $Q_3$ be the first and third sample quartiles of the distances $\hat D_1,\ldots,\hat D_n$. Following the boxplot rule \una{\citep{tukey1977exploratory,hoaglin1986performance}}, we use the cutoff
\[
    U = Q_3 + 1.5\,(Q_3-Q_1),
\]
and flag surface $i$ if $\hat D_i>U$, \una{where $U$ is model dependent. To compare several fits (e.g., varying the number of basis functions and the truncation levels), we divide each distance by the cutoff of its own model fit. A surface is then flagged if the ratio ${\hat D_i}/U$ exceeds one.}

\subsection{Video data}\label{subsec:videodata}

\begin{figure}[!htbp]
    \centering
    \includegraphics[width=\linewidth]{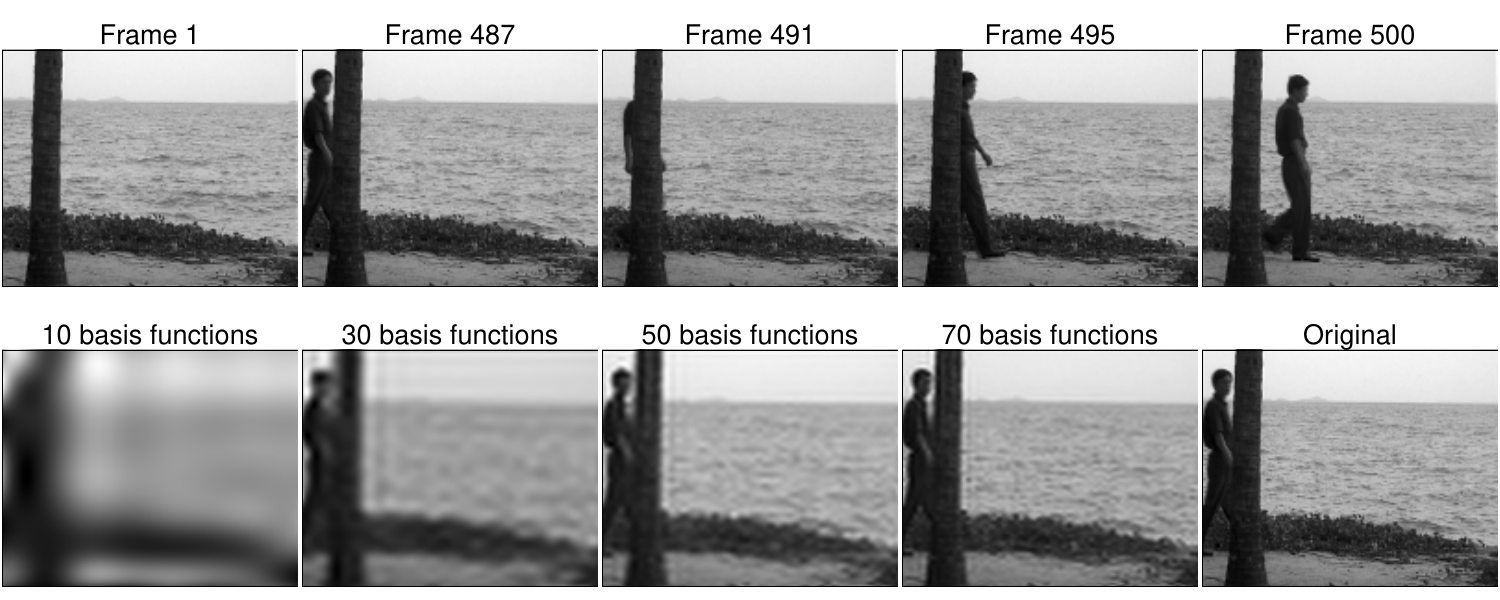}
    \caption{The top row shows grayscale frames 1, 487, 491, 495, and 500.
    The bottom row shows frame 487 reconstructed with 10, 30, 50, and 70
    cubic B-splines per image direction, followed by the original grayscale
    frame.}
    \label{fig:vid_1}
\end{figure}

The beach surveillance video of \citet{videodata} contains 633 frames of
$128\times160$ pixels. We average the three color channels at each pixel
and treat the resulting grayscale image as a surface over the two image
coordinates. The first 480 frames show the beach, the sea, and a tree on
the left. A man enters from the left in frame~481. He is visible beside
the tree in frame~487, largely hidden behind its trunk in frame~491, and
emerges on the right in frame~495. By frame~500 he is clearly visible
again and remains in the scene for the rest of the sequence
(Figure~\ref{fig:vid_1}).

We fit each frame using a tensor product of cubic
B-splines with $M$ basis functions in each image direction, for
$M\in\{10,30,50,70\}$. The reconstructions of frame~487 show what this
choice means for the image. With $M=10$, the man's silhouette blends into
the tree and little of the texture of the water remains. As $M$ increases,
both his outline and the waves become easier to distinguish.

For each $M$, we fit the MMCD to all 633 coefficient matrices of size
$M\times M$. We choose the {smallest truncation levels $m_1$ and $m_2$ for which the retained eigenfunctions account for}
at least $99\%$ of the estimated variance in each direction in that spline representation. As a benchmark, we also fit the MMCD directly to the $128\times160$ pixel
matrices and compute their full matrix Mahalanobis distances using
\eqref{eq:mmd}, as in \citet{mmcd}. We label this curve \emph{Raw}.
\una{Note that this benchmark differs from the spline fits in two ways: it is not smoothed, and it is not truncated.} For each of the five curves, we compute the boxplot fence from
all 633 unsquared distances.

\begin{figure}[!htbp]
    \centering
    \includegraphics[width=0.85\linewidth]{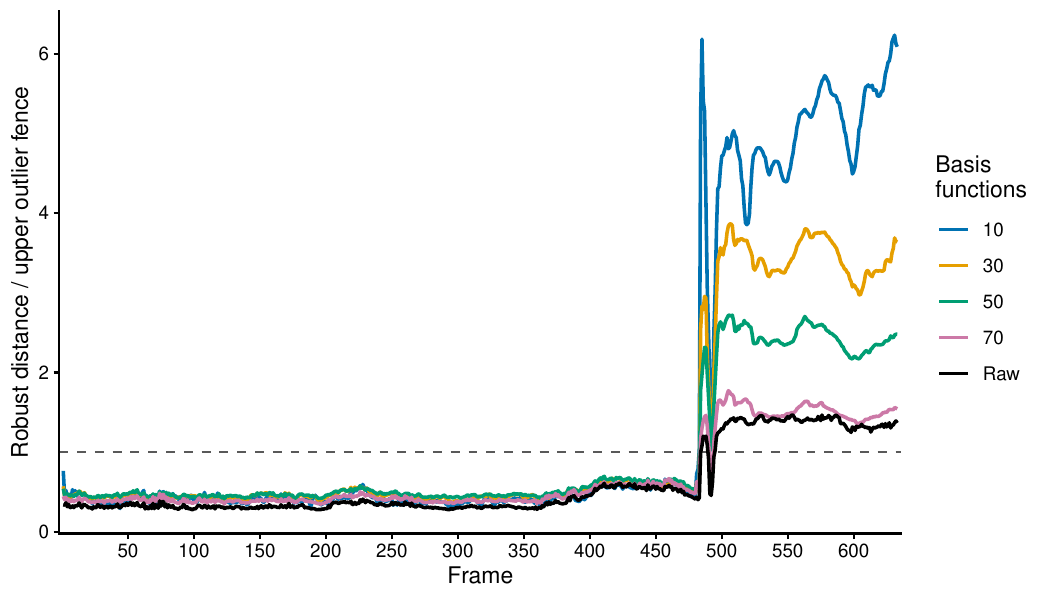}
    \caption{Robust distance of each video frame divided by the upper
    boxplot fence for its own fit. The four spline curves are labeled by
    the number of basis functions in each image direction. The black
    curve uses the raw pixel matrices. The dashed line at one marks the
    cutoff for all five curves.}
    \label{fig:vid_2}
\end{figure}

All five curves stay below one throughout the first 480 frames, including
the rise in distances around frames 370--450 (Figure~\ref{fig:vid_2})\una{, which {may be} due to the strong wind}. 
The first crossing occurs in frame~483 with $M=10$, in frame~484 for the
other three spline fits, and in frame~485 for the raw images. By frame~487, the distance is about 5.3 times its cutoff for $M=10$ and about 1.2 times its cutoff for the raw images. 

All five distances drop as the man passes behind the tree. The raw curve
falls below its cutoff in frames 490--494. The $M=70$ and $M=50$ curves
also fall below one, in frames 491--493 and 492--493, respectively. The
two coarser fits stay above one throughout this passage. From frame~495
to the final frame, all five fits exceed their cutoffs. The coarsest fit
thus gives a clear indication of the man's appearance even when his
outline is difficult to discern in the reconstruction. The finer fits
track his brief disappearance behind the tree more closely.

Finally, Table \ref{tab:videodata_time} shows the computation times in seconds for the smoothing of the data, computation time of the MMCD algorithm, and their sum for different numbers of basis functions in the first four rows. The last row shows the computation time for the MMCD algorithm on the raw, matrix-variate data. The smoothing was done with the \emph{fda} package. For both the {raw and the smoothed data}, the \emph{mmcd} function of the \emph{robustmatrix} package was used to calculate the MMCD. \una{On the raw pixel matrices, the MMCD takes more than twice as long as smoothing and fitting with $M=70$.} All experiments ran on a machine with an Intel(R) Core(TM) Ultra 7 155H and 32 GB RAM in R 4.6.2.

\begin{table}[!htbp]
\centering
\caption{Computation times in seconds for smoothing, for the MMCD, and in total, for $M$ cubic B-splines per image direction and for the raw $128\times160$ pixel matrices.}
\label{tab:videodata_time}
\begin{tabular}{lrrr}
\toprule
$M$ & Smoothing & MMCD & Total \\
\midrule
10  & 2.03    & 1.77    & 3.80 \\
30  & 24.05   & 33.61   & 57.66 \\
50  & 163.81  & 195.46  & 359.27 \\
70  & 2861.11 & 1076.27 & 3937.38 \\
Raw & --      & 8311.49 & 8311.49 \\
\bottomrule
\end{tabular}
\end{table}
\FloatBarrier

\subsection{Wind data}\label{subsec:winddata}

\una{We analyze operational ensemble forecasts of the European Centre for Medium-Range Weather Forecasts (ECMWF), which are available free of charge to academic users \citep{ecmwfdata}. Each ensemble member gives the forecast wind speed in m\,s$^{-1}$  
on a regular $1.5^\circ$ grid, with longitudes $-180^\circ,\ldots,178.5^\circ$ and latitudes $-90^\circ,\ldots,90^\circ$. Each surface is thus observed on a $240\times121$ grid, and it is periodic in longitude. We use 50 members of the forecast initialized on 13 March 2026 for 17 March 2026, that is, with a lead time of four days. To obtain a sample with known outliers, we randomly replace 10 of these members by members of the forecast initialized on 10 March 2026 for the same day. All 50 surfaces thus forecast the same day, but 10 of them with a lead time of seven days. These come from a different initial state and have a longer lead time, so they are expected to differ from the four-day forecasts. Our goal is to flag them.}

\begin{figure}[!htbp]
    \centering
    \includegraphics[width=0.86\linewidth]
        {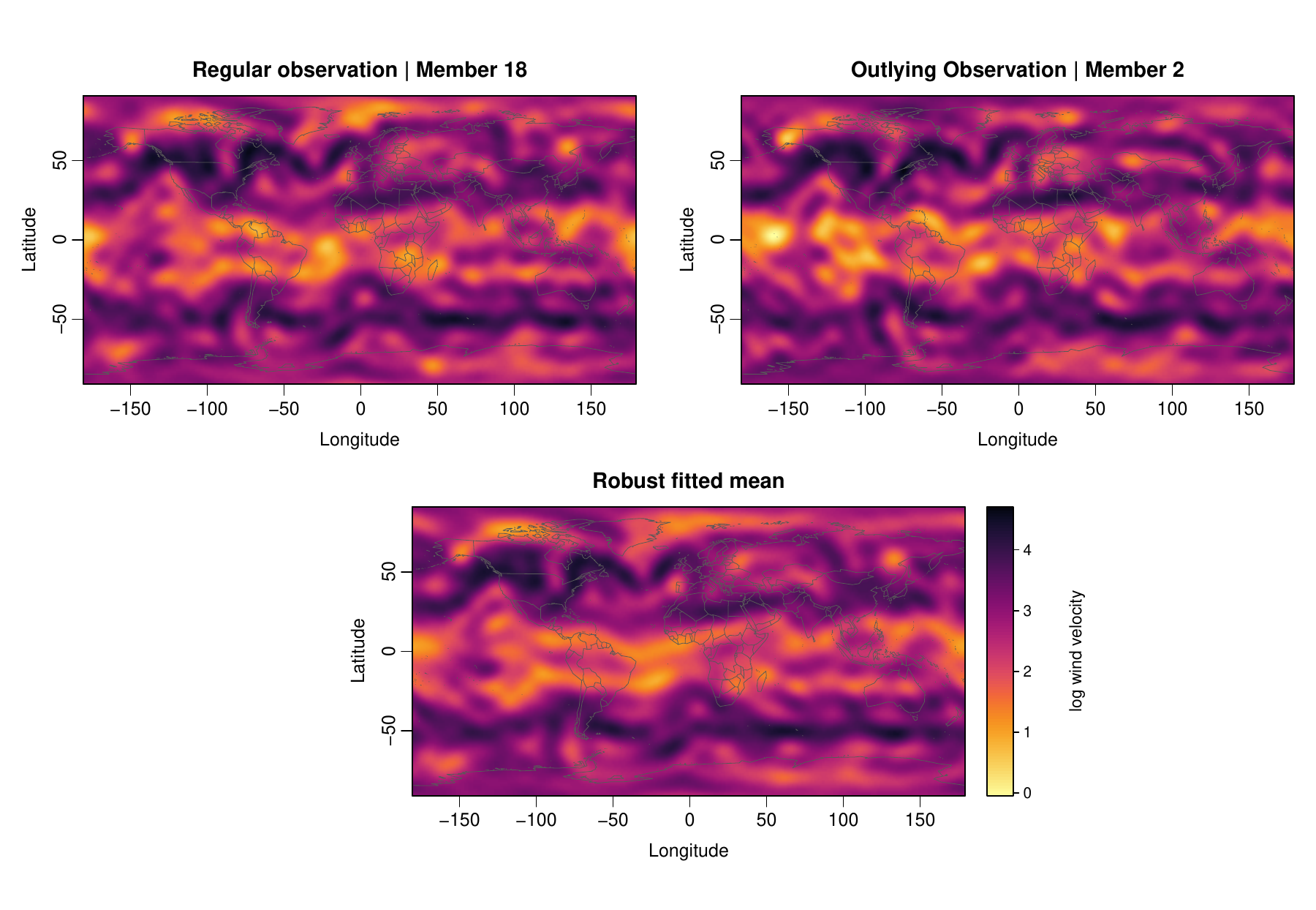}
    \caption{\una{A smoothed four-day forecast (regular), a smoothed seven-day forecast (outlying), and the smoothed robust mean.}}
    \label{fig:winddata_1}
\end{figure}

\una{Since wind speeds are positive and right-skewed, we analyze log-velocities instead. We represent each surface by $41$ Fourier basis functions in longitude and $21$ Fourier basis functions in latitude, and keep $99\%$ of the variance in each direction. The Fourier basis is chosen due to periodicity in the longitude direction. Figure~\ref{fig:winddata_1} shows a smoothed four-day forecast (regular observation), a smoothed seven-day forecast (outlier), and the smoothed robust mean.}

\FloatBarrier

\begin{figure}[!htbp]
    \centering
    \includegraphics[width=0.88\linewidth]
        {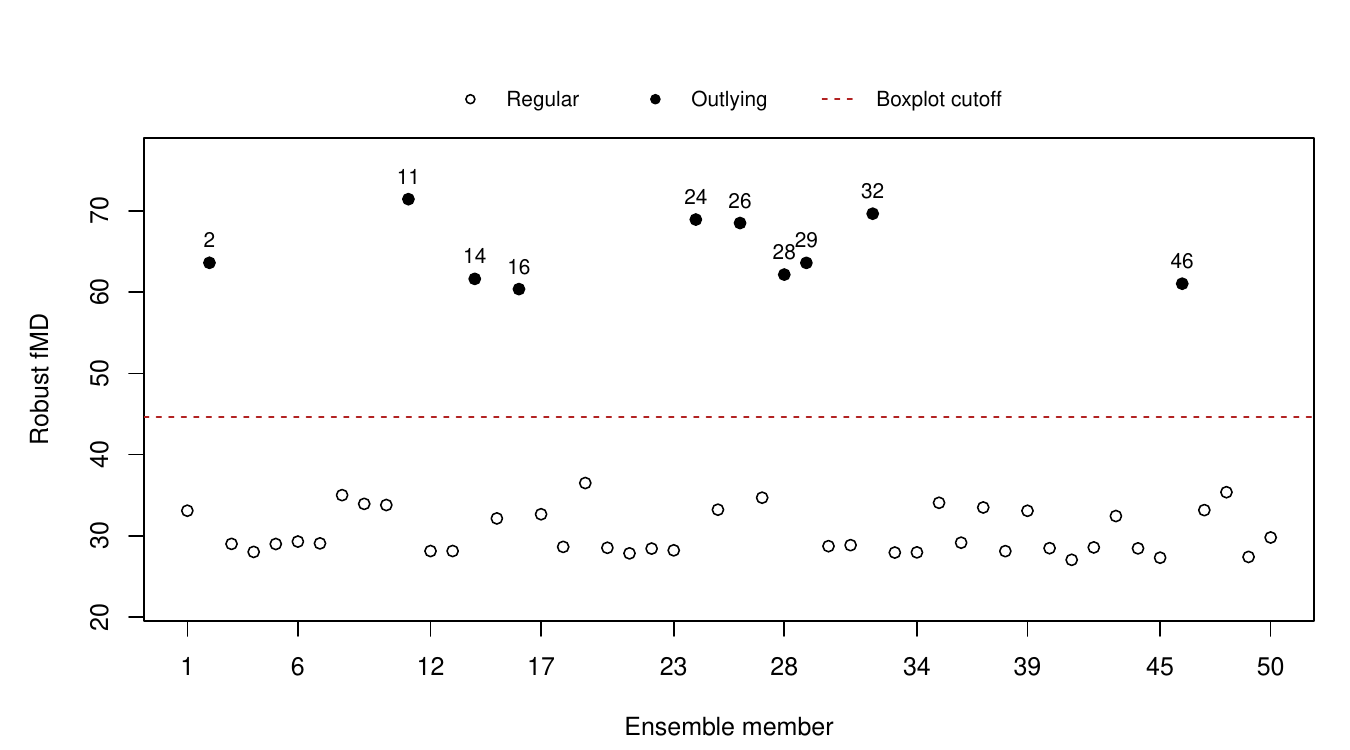}
    \caption{Robust distances of the 50 ensemble members. The red line indicates the boxplot fence.}
    \label{fig:winddata_2}
\end{figure}

\una{We fit the MMCD to the coefficient matrices as described at the beginning of this section. Compared with the raw grids, the coefficient matrices are {smaller and less noisy, which reduces the computation time, as illustrated for the video data in Table~\ref{tab:videodata_time}}. Figure~\ref{fig:winddata_2} shows the robust distances together with the cutoff using the boxplot rule. All 10 seven-day forecasts exceed the cutoff, and none of the four-day forecasts does.}

\FloatBarrier

\section{Classification}\label{sec:classification}

\una{In distance-based classification, a new surface is assigned to the class to which it has the smallest distance. As the distance, we take the rsMD with respect to the mean and the covariance of each class. Both are estimated from the class's training observations under the separable model. However, the aim is not to describe each class as well as possible, but to separate the classes. What matters is thus how much the class means differ along a direction, relative to the variation within the classes. Hence, a direction that explains little of the within-class variance can still be important for classification.}

\una{Here, as throughout, we work with a finite representation of the surfaces, either the tensor product representation from Section \ref{sec:estimation} or the raw grid matrices with the Frobenius inner product. We denote its dimension by $M_1\times M_2$.} For a surface $x$ and class $g$, let $a_{gij}(x)=\langle x-\hat\mu_g,\hat\xi_{gi}\otimes\hat\zeta_{gj}\rangle$ be its centered projection (score) onto a product direction, and let $\nu_{gij}=\hat\lambda_{gi}\hat\gamma_{gj}$ be the fitted variance in that direction. \una{Here, $\hat\lambda_{gi}$, $\hat\gamma_{gj}$, $\hat\xi_{gi}$ and $\hat\zeta_{gj}$ are the estimated eigenvalues and eigenfunctions of the covariance factors of class $g$ in this representation.} We compare three classifiers\una{, which for each class use the same} retained rectangle $I_g=\{1,\ldots,m_{1g}\}\times\{1,\ldots,m_{2g}\}$.
\begin{itemize}
\item[(i)] The first classifier assigns \una{$x$} to the class minimizing its projected $L^2$ distance: 
$\displaystyle L_g^2(x)=\sum_{(i,j)\in I_g}a_{gij}(x)^2.$
{With all directions retained, it is the nearest-centroid rule.}
\item[(ii)] The second classifier assigns $x$ to the class $g$ that minimizes the squared rsMD \eqref{eq:fctMDrs}: $\displaystyle Q_g(x)=\sum_{(i,j)\in I_g}\frac{a_{gij}(x)^2}{\nu_{gij}}.$ 
We \una{refer to this classifier} as quadratic rsMD, since the eigenvalues and {eigenfunctions} are estimated separately for each \una{class}. \una{If a pooled covariance estimate were used for all classes, it would be linear discriminant analysis (LDA) under the separable covariance model, which is appropriate if all classes have the same covariance.} The quadratic term alone can favor a class that retains fewer directions, since it sums fewer nonnegative terms. {The same holds for $L_g^2$.}
\item[(iii)] The third \una{classifier assigns $x$ to the class $g$ that} minimizes $Q_g(x)+\ell_g$, where $\ell_g=\sum_{(i,j)\in I_g}\log\nu_{gij}$ is the log determinant of the covariance on the retained directions. With all directions retained, this is Gaussian quadratic discriminant analysis (QDA) under the separable covariance model\una{, and we refer to it as QDA}. A more dispersed class can give a small quadratic distance, but a larger covariance determinant increases its score. \una{With equal class priors, as in our application, the priors contribute a constant.} {Under truncation, we evaluate $Q_g(x)+\ell_g$ on the retained rectangle $I_g$ of each class. If the rectangles differ in size, the scores of different classes are sums over different numbers of directions and are then not exactly comparable. With all directions retained, every class uses the same $M_1M_2$ directions and this issue does not arise.}
\end{itemize}

\una{We next show why the truncation level matters for classification. Consider two classes $g$ and $g'$ in the population{, each with a separable covariance}, and take $g$ as the reference class. Let $\lambda_{gi}$, $\gamma_{gj}$, $\xi_{gi}$ and $\zeta_{gj}$ be the eigenvalues and {eigenfunctions} of its covariance factors, let $\delta=\mu_{g'}-\mu_g$, and let $\delta_{ij}=\langle\delta,\xi_{gi}\otimes\zeta_{gj}\rangle$ be the score of $\delta$ in the product direction $(i,j)$. The squared rsMD between the class means is
\begin{equation}\label{eq:mean_split}
\Delta^2=\sum_{i=1}^{M_1}\sum_{j=1}^{M_2}\frac{\delta_{ij}^2}{\lambda_{gi}\gamma_{gj}}
=\underbrace{\sum_{(i,j)\in I_g}\frac{\delta_{ij}^2}{\lambda_{gi}\gamma_{gj}}}_{=\Delta_{I_g}^2}
+\sum_{(i,j)\notin I_g}\frac{\delta_{ij}^2}{\lambda_{gi}\gamma_{gj}} .
\end{equation}
Truncation to $I_g$ keeps only $\Delta_{I_g}^2$. The proportion of variance explained by $I_g$ depends only on the eigenvalues $\lambda_{gi}\gamma_{gj}$ for $(i,j)\in I_g$. {In contrast}, the part of $\Delta^2$ that is lost depends on the mean difference, and each omitted term is divided by {a product $\lambda_{gl}\gamma_{gl}$ with $(k,l)\notin I_g$ in which at least one factor is a discarded, and hence small, marginal eigenvalue}. Thus, no percentage of variance explained (PVE) threshold below one can guarantee that the separation between the classes is kept. Namely, if $\delta=c\,\xi_{gk}\otimes\zeta_{gl}$ for some $(k,l)\notin I_g$ and $c\neq0$, then $\Delta_{I_g}=0$, whereas $\Delta^2=c^2/(\lambda_{gk}\gamma_{gl})$ can be arbitrarily large. For instance, with two directions of variances $99$ and $1$ and $\delta=(0,3){'}$ in these directions, a $95\%$ threshold retains only the first direction, along which the means coincide, whereas $\Delta^2=9$. For a discussion of why the directions of largest variance need not separate groups of matrix-valued data, see \citet{kurtosis_una}.}

For two classes with a common covariance $\mathcal K$, and hence a common retained set $I$, the second classifier is a truncated version of Fisher's linear discriminant rule \citep{fisher1936use}. Using the Cauchy-Schwarz inequality, one can directly see that among all directions $w$ in the span of the retained product {eigenfunctions}, Fisher's criterion $\langle w,\delta\rangle^2/\langle w,\mathcal K w\rangle$ is maximized by $w\propto\sum_{(i,j)\in I}(\lambda_i\gamma_j)^{-1}\delta_{ij}\,\xi_i\otimes\zeta_j$, with maximum value $\Delta_I^2$. 

Thus, truncation reduces the attainable separation from $\Delta^2$ to $\Delta_I^2$. If, in addition, the classes are Gaussian {with equal prior probabilities and known parameters}, the truncated rule misclassifies with probability $\Phi(-\Delta_I/2)$, where $\Phi$ denotes the standard normal distribution function \citep[see, e.g.,][Ch.~6]{anderson2003introduction}, which is again smallest without truncation.

With estimated means, however, each retained direction also adds noise. For independent samples and a known common covariance, $\mathbb E\,\hat\Delta_I^2=\Delta_I^2+|I|\,(1/n_g+1/n_{g'})$ \citep{bickel2004some,fan2008high}. {Heuristically, a direction is worth keeping only if its contribution to $\Delta^2$ is not small compared with the noise $1/n_g+1/n_{g'}$ that it adds.} This trade-off is why we choose the truncation level based on its effect on held-out classification, rather than on a fixed proportion of variance. In particular, the candidate truncation levels should include not only pairs $(m_1,m_2)$ whose retained variance {in each coordinate} reaches fixed target ${\mathrm{PVE}}<1$, but also the full levels $m_1=M_1$ and $m_2=M_2$.

\una{Note that the representation itself already acts as a truncation. Directions that it cannot represent are lost, however well they separate the classes. For the surfaces themselves, the squared distance between the class means can thus be larger than $\Delta^2$, and even infinite \citep{delaigle2012achieving}. A rich representation, with a large number of basis functions, can represent more of the directions that separate the classes. However, it also contains many directions with very small variance that are poorly estimated and mostly add noise, yet are at the same time largely amplified in the rsMD. Hence, both the number of basis functions and the truncation level control the trade-off between separation and noise. In Section~\ref{subsec:oliveoil}, we therefore choose both by {cross-validated classification error on the training data}.}

The omitted directions may account for only a small part of the squared $L^2$ distance $\|\delta\|^2=\sum_{i,j}\delta_{ij}^2$ between the class means, but for a large part of $\Delta^2$. To see which directions separate two classes in practice, we use the share of each direction in the squared rsMD between the estimated class means. With $\hat\delta_{ij}=a_{gij}(\hat\mu_{g'})$, this share is
\begin{equation}\label{eq:mean_diff}
s_{gg'}(i,j)=\frac{\hat\delta_{ij}^2/\nu_{gij}}{\sum_{i'=1}^{M_1}\sum_{j'=1}^{M_2}\hat\delta_{i'j'}^2/\nu_{gi'j'}},\qquad i\leq M_1,\ j\leq M_2.
\end{equation}
The shares are nonnegative and sum to one.

\subsection{Olive oil data}\label{subsec:oliveoil}

\begin{figure}[!htbp]
  \centering
  \includegraphics[width=0.88\linewidth]{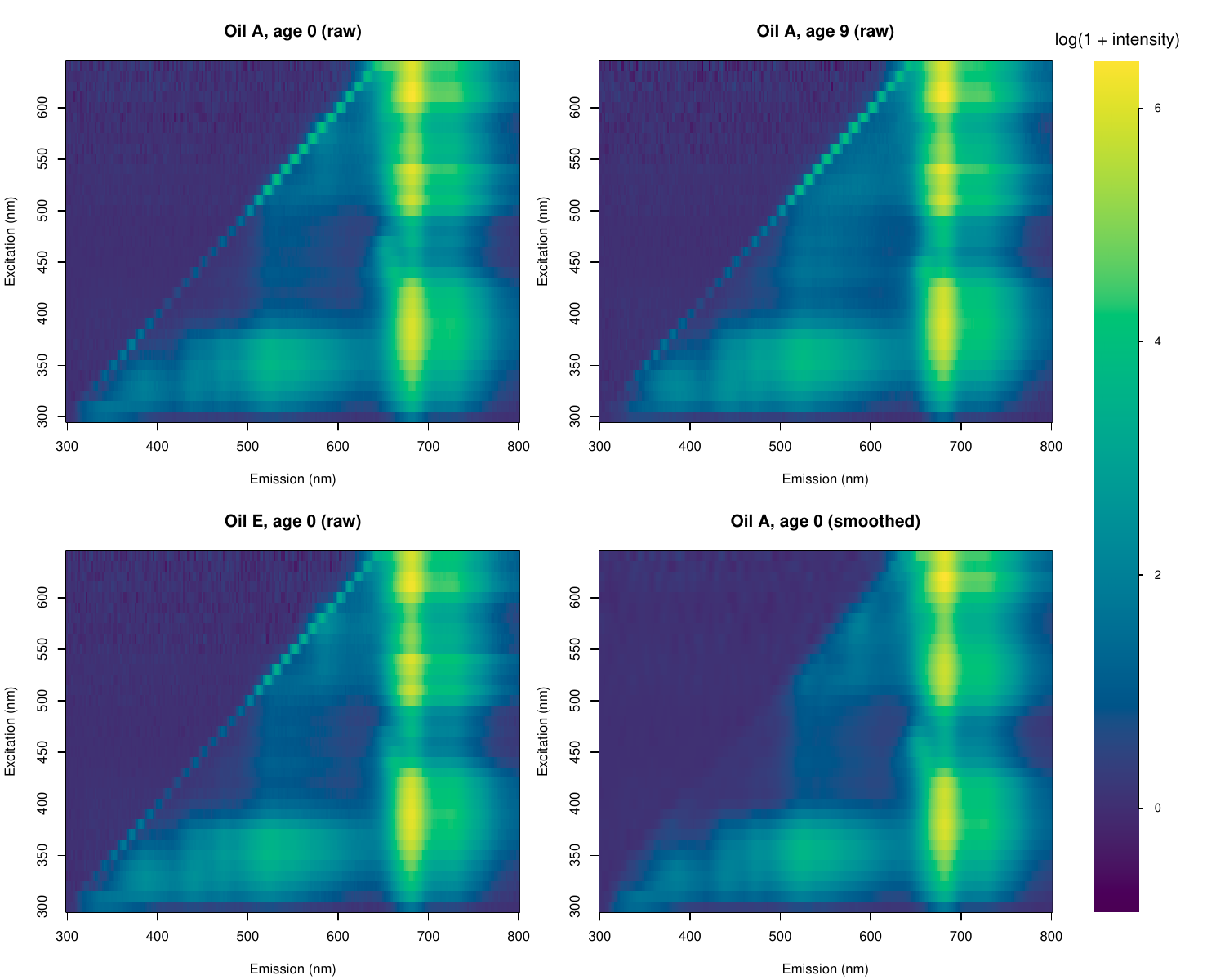}
  \caption{Fluorescence EEMs on the $\log(1+\text{intensity})$ scale. The top row shows oil A at steps 0 and 9. The bottom row shows fresh oil E and the smoothed surface for fresh oil A. The three raw panels show the measured Rayleigh band. The smoothed panel uses the band-corrected data.}
  \label{fig:oliveoil_1}
\end{figure}

The data of \citet{oliveoildata} consist of 24 extra virgin olive oils measured at ten age steps during accelerated aging at $60^\circ\mathrm{C}$. Step~0 is the fresh oil, and step~9 is measured after 53 days. Each of the 240 observations is a fluorescence excitation-emission matrix (EEM) on a grid of 251 emission wavelengths (300--800\,nm) and 35 excitation wavelengths (300--640\,nm). The task is to predict the age step of an oil that was not used in training. Figure~\ref{fig:oliveoil_1} shows how the EEM of one oil changes with age and how fresh oils differ from each other.

For classification, we transform each intensity $u$ to $\log(1+u)$ and replace measurements in the Rayleigh band around equal emission and excitation wavelengths by local averages. The raw analysis uses these corrected grid matrices directly, with the Frobenius inner product. The smoothed analysis fits tensor products of cubic B-splines with equally spaced knots by least squares and uses the spline Gram matrices for the functional $L^2$ inner product. After fitting, we omit two rows and two columns at each end of the coefficient matrix. These correspond to splines supported near the wavelength boundaries\una{, whose coefficients are poorly determined}. Starting with $K_s$ emission splines and $K_t$ excitation splines thus leaves $(K_s-4)\times(K_t-4)$ coefficients. \una{Since there are no apparent outliers,} for both representations, we estimate the class means and covariance factors by the matrix maximum likelihood estimator (MMLE) as in Section~\ref{subsec:mmcd}.

We consider $K_s\in\{30,50,70,100,120\}$ and $K_t\in\{10,15,20,25\}$. The $100\times10$ and $120\times10$ fits {($96\times6$ and $116\times6$ coefficients after trimming)} exceed \una{the bound for the existence of the MMLE \citep{drton2021existence}} in the smallest training folds, and are thus omitted.

For each class and each coordinate separately, we retain the fewest leading eigenfunctions whose cumulative PVE reaches $\tau\in\{0.95,0.99,0.995,1\}$. At $\tau=1$, all fitted directions are retained. {Since the threshold is applied to each coordinate, the retained rectangle explains at least $\tau^2$ of the total fitted variance.} The 18 spline representations and the raw matrices, each evaluated at four thresholds with three scoring rules, give 228 settings.

We repeat six-fold cross-validation five times, keeping all ten measurements of an oil together. Each outer split reserves four oils for testing. Within the other 20 oils, five-fold cross-validation uses 16 oils for fitting and four for validation. We select the setting with the lowest mean absolute error (MAE) in the inner folds, refit on the 20 training oils, and predict the four test oils. MAE measures the mean number of age steps between the predicted and observed labels. We also report the percentages predicted exactly and within one step. Each oil appears in one test fold per repetition, giving 1,200 held-out predictions of 240 distinct EEMs.

\begin{table}[!htbp]
  \centering
  \caption{Olive oil classification in the 30 outer test folds. The first six rows tune the settings within the indicated representation and score. The last row allows the inner folds to choose among all 228 settings.}
  \label{tab:olive_oil_classification}
  \begin{tabular}{@{}llrrr@{}}
    \toprule
    Representation & Classification score & MAE & Exact (\%) & Within one (\%) \\
    \midrule
    Raw      & $L^2$                 & 1.858 & 23.42 & 51.75 \\
    Raw      & Quadratic rsMD        & 1.028 & 34.08 & 72.17 \\
    Raw      & {QDA} & 0.970 & 38.17 & 75.00 \\
    \addlinespace
    Smoothed & $L^2$                 & 1.948 & 20.83 & 48.00 \\
    Smoothed & Quadratic rsMD        & 0.750 & 45.67 & 84.25 \\
    Smoothed & {QDA} & 0.728 & 47.67 & 85.25 \\
    \midrule
    \multicolumn{2}{@{}l}{Selection across all settings} & 0.731 & 47.42 & 84.83 \\
    \bottomrule
  \end{tabular}
\end{table}

Both Mahalanobis rules give smaller age-step errors than $L^2$ for either representation (Table~\ref{tab:olive_oil_classification}). Smoothing further reduces the MAE for both Mahalanobis rules, while the $L^2$ error increases from 1.858 to 1.948. Adding the log determinant reduces the MAE from 1.028 to 0.970 for the raw matrices and from 0.750 to 0.728 for the smoothed surfaces. Allowing the inner folds to choose among all settings gives an MAE of 0.731, with $47.42\%$ of predictions exact and $84.83\%$ within one step.

We also evaluate each fixed setting on the same outer folds. The smallest MAE in this comparison is 0.680, obtained with smoothed QDA, $50\times10$ initial splines ($46\times6$ after trimming), and all directions \una{retained}. Holding the representation and the QDA rule fixed, the MAEs at $95\%$, $99\%$, and $99.5\%$ PVE per coordinate are 2.276, 1.360, and 1.274, respectively. At full PVE, omitting the log determinant increases the MAE only from 0.680 to 0.693. Thus, truncation has a larger effect on the age-step error than the determinant term. 
The last row of the table evaluates the full selection procedure on oils held out of tuning.

\begin{figure}[!htbp]
  \centering
  \includegraphics[width=0.69\linewidth]{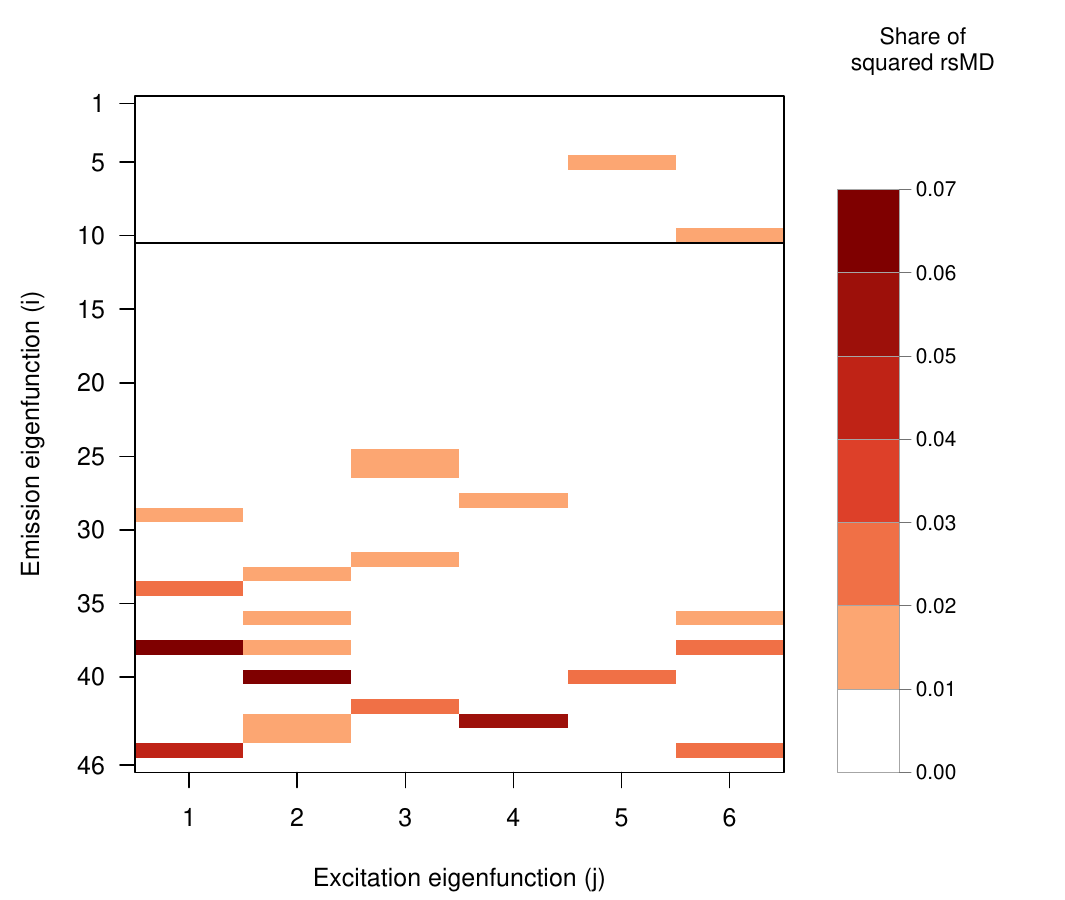}
  \caption{Directional shares of the full squared rsMD between the means of steps 7 and 6, using the covariance of step~7. \una{Each cell $(i,j)$ shows the share $s_{76}(i,j)$ from \eqref{eq:mean_diff}.} Rows index emission eigenfunctions and columns index excitation eigenfunctions. The horizontal line separates the 10 retained emission directions from the 36 discarded directions. All six excitation directions are retained.}
  \label{fig:oliveoil_2}
\end{figure}

Figure~\ref{fig:oliveoil_2} applies \eqref{eq:mean_diff} to the spline fit with $50\times10$ initial splines and shows the difference between age step~7 and age step~6, with age step~7 as the reference class. In age step~7, the first 10 emission directions explain $99.56\%$ of the emission variance. All 6 excitation directions are required to obtain more than $99.5\%$ in this direction. Discarding the 216 product directions below the black line reduces the squared rsMD from $43.40$ to $4.75$, a loss of $89.04\%$. The same directions carry only $1.08\%$ of the squared $L^2$ difference between the means. \una{These are plug-in values based on estimated means and covariances. They are inflated by estimation noise, most strongly in the directions of small variance (see the expression for $\mathbb E\,\hat\Delta_I^2$ in Section~\ref{sec:classification}), and should be read as an illustration of where the estimated separation is located rather than as an estimate of its size. The evidence that the discarded directions carry information about the age step comes from the held-out errors reported above.} 

\begin{figure}[!htbp]
  \centering
  \includegraphics[width=0.69\linewidth]{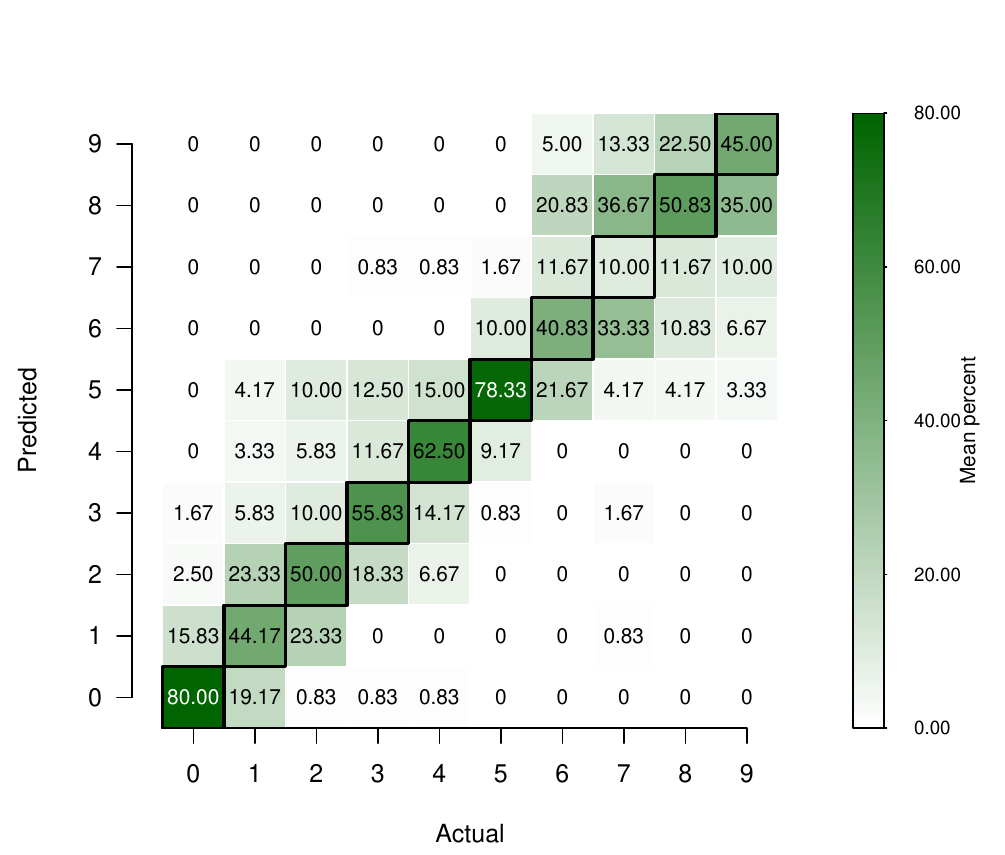}
  \caption{Mean confusion matrix over the 30 outer test folds for smoothed QDA with $50\times10$ initial splines and full PVE. Columns give the actual age step and rows the predicted step. Each cell is the mean percentage of test oils per fold with that combination. Each column sums to 100 before rounding.}
  \label{fig:oliveoil_3}
\end{figure}

Figure~\ref{fig:oliveoil_3} shows where the best fixed setting makes errors. Of the 1,200 held-out predictions, 621 are exact ($51.75\%$) and 1,032 are within one step ($86\%$). Fresh oils are correctly identified in 96 of 120 predictions ($80\%$). Step~7 is harder to distinguish. Of its 120 predictions, only 12 are exact, while 40 are assigned to step~6 and 44 to step~8.
\FloatBarrier

\section{Conclusions}
\label{sec:conclusion}
\una{In this work, we introduced the truncated random-surface Mahalanobis distance (rsMD) and studied its estimation under a separable covariance model. Representing the surfaces in a finite tensor-product basis, we showed that separability of {the covariance of} a surface is equivalent to a Kronecker structure of the covariance of its coefficient matrix (Theorem~\ref{BigTheoremRS}). Consequently, the rsMD can be computed from the coefficient matrices alone, and with all basis directions retained, it coincides with the matrix Mahalanobis distance of the coefficients (Theorem~\ref{BigTheoremRS2}). This makes established methods for matrix-variate data available for random surfaces. In particular, the MMCD estimator of \citet{mmcd} yields robust estimates of the mean and covariance functions, and hence robust distances. Working with the coefficient matrices instead of the raw grids reduces the computation time considerably (Table~\ref{tab:videodata_time}).}

\una{The applications illustrate both uses of the distance. In the video data, all fits flagged the frames shortly after a person enters the scene. In the wind data, the robust distances flagged all ten seven-day forecasts and none of the four-day forecasts. In the olive oil data, the Mahalanobis-type rules reduced the mean absolute error of the predicted age step from about $1.9$ for the $L^2$ distance to about {$0.73$-$0.75$ for the smoothed surfaces}. The classification example also showed that the truncation level should be chosen differently from that used to describe a single population. Directions with little within-class variance can carry {a large part} of the separation between the classes, and retaining all directions gave clearly smaller errors than truncation at $95\%$ to $99.5\%$ of the variance {in each coordinate}. Note that the rsMD can also be used in other distance-based methods, such as $k$-nearest neighbors or distance-based clustering.}

\una{Several questions remain open. Separability is a strong assumption. Proposition~\ref{prop:misspec} shows that, under misspecification, the likelihood-standardized {full} distance remains correctly centered but{, for Gaussian coefficients,} is more variable than under the model, which affects $\chi^2$-based cutoffs. Bounds on the error of the distance in terms of a measure of non-separability would thus be valuable. Moreover, in our applications, the number of basis functions and the truncation level were {fixed in advance, compared over several values, or chosen} by cross-validation, and an automated choice is a topic for further research. The contamination model considered here is case-wise, whereas images may also contain cell-wise contamination \citep{ALYZ}. It would also be interesting to decompose the distance of a single surface into contributions of regions of $\mathcal S\times\mathcal T$, in the spirit of \citet{MayrhoferFDA2026}, which would make outlier detection and classification more interpretable. Finally, for global fields such as wind data, a spherical harmonic basis would better respect the geometry of the sphere than the Fourier basis used here. Since spherical harmonics do not form a tensor-product basis in longitude and latitude, this would require an extension of the present framework}.

\section*{Acknowledgements}
We thank Helwig Hauser from the University of Bergen for preparing the wind ensemble data used in Section \ref{subsec:winddata}, and Clemens Spensberger and Thomas Spengler also from {the} University of Bergen for providing access to the underlying ECMWF forecasts. 
This research was funded in whole or in part by the Austrian Science Fund (FWF) 10.55776/PAT1440125.


\appendix


\section{Proofs}\label{sec:supp_proofs}

\begin{lemma}\label{lemma:fMD_equality} 
Let $X$ be a centered random process in $L^2(\mathcal D)$, where $\mathcal D$ is $\mathcal S$, $\mathcal T$ or $\mathcal S\times\mathcal T${, and} whose covariance operator has eigenpairs $(\pi_i,\tau_i)$, with $\pi_m>\pi_{m+1}$. Let $\{\nu_i\}_{i\geq1}$ be an orthonormal basis of $L^2(\mathcal D)$ with $\operatorname{span}(\nu_1,\ldots,\nu_M)\supseteq\operatorname{span}(\tau_1,\ldots,\tau_m)$, and let $\hat X^{(M)}=\sum_{i=1}^M\langle X,\nu_i\rangle\nu_i$. Then the leading $m$ eigenpairs of the covariance operator of $\hat X^{(M)}$ are $(\pi_i,\tau_i)$, $i\leq m$, and $\langle\hat X^{(M)},\tau_i\rangle=\langle X,\tau_i\rangle$ for $i\leq m$. {Consequently}, $\rsMD(\hat{X}^{(M)}|l)=\rsMD(X|l)$ for all $l\leq m$.
\end{lemma}

\begin{proof}[Proof of Lemma \ref{lemma:fMD_equality}]
 Let us assume that we have a centered random element $X$ of $L^2(\mathcal D)$ and that $\pi_m>\pi_{m+1}$. Let $\{\tau_i\}_{i \geq 1}$ be the eigenfunctions of the covariance operator of $X$ (completed by an orthonormal basis of its null space, so that they form an orthonormal basis of $L^2(\mathcal D)$) and let $X^{(m)} = \sum_{i=1}^{m} \langle X, \tau_i \rangle \tau_i$ be the best {rank-$m$} approximation of $X$. Furthermore, let $\{\nu_i\}_{i \geq 1}$ be an orthonormal basis of $L^2(\mathcal D)$. For $M \in \mathbb{N}$ with $M \geq m$ we have that the $\{\nu_i\}_{i = 1}^{M}$ form an $M$-dimensional subspace of $L^2(\mathcal D)$. We assume that the condition
\begin{equation}
    \operatorname{span}(\nu_1, \ldots , \nu_M) \supseteq \operatorname{span}(\tau_1, \ldots , \tau_m)
\label{cond:span}
\end{equation}
is fulfilled. We will show that $X^{(m)}$ is also the best {rank-$m$} approximation of $\hat{X}^{(M)} = \sum_{i=1}^{M} a_i \nu_i$, that is, that $(\pi_i,\tau_i)$, $i\leq m$, are the leading $m$ eigenpairs of the covariance operator of $\hat X^{(M)}$. Let therefore $X = \sum_{i=1}^{\infty} a_i \nu_i$, where $a_i = \langle X, \nu_i \rangle$.

We then make a transformation of the first $M$ basis elements $\bm{\nu} = (\nu_1, \ldots , \nu_M)$ in the following way.
\begin{equation*}
\tilde{\bm{\nu}} = \bm{O} \bm{\nu} =
(\tau_1, \ldots, \tau_m, \tilde{\nu}_{m+1}, \ldots, \tilde{\nu}_{M})^{\prime} \in \mathbb{R}^M,
\end{equation*}
where $\bm{O} \in \mathbb{R}^{M \times M}$ is{, without loss of generality, an orthogonal} matrix. This transformation is possible since we assume that condition \eqref{cond:span} holds. Denoting $\bm{a} = (a_1, \ldots , a_M)^{\prime}$ we then have
\begin{align}
\label{eq:orth_a}
    X &= \sum_{i =1}^{\infty} a_i \nu_i = \sum_{i=1}^{M} a_i \nu_i + \underbrace{\sum_{i=M+1}^{\infty} a_i \nu_i}_{=:R}
    = \bm{a}^{\prime} \bm{\nu} + R =  \bm{a}^{\prime} \bm{O}^{\prime} \bm{O} \bm{\nu} + R = (\underbrace{\bm{O} \bm{a}}_{=:\tilde{\bm{a}}}) ^{\prime} \tilde{\bm{\nu}} + R \\
    &= \sum_{i=1}^{M} \tilde{a}_i \tilde{\nu}_i + R = \sum_{i=1}^{m} \tilde{a}_i {\tau}_i + \sum_{i=m+1}^{M} \tilde{a}_i \tilde{\nu}_i + R, \nonumber
\end{align}
where $\tilde{\bm{a}} = (\tilde{a}_1, \ldots, \tilde{a}_M)$. \eqref{eq:orth_a} also implies $\tilde{a}_i = \langle X, \tau_i \rangle$ for $i \in \{1, \ldots , m \}.$
Now we define $\hat{X}^{(M)} = \sum_{i =1}^{M} a_i \nu_i$ as the {rank-$M$} approximation of $X$ with the basis $\{\nu_i\}_{i\geq 1}$. Using \eqref{eq:orth_a} we get
\begin{equation*}
    \hat{X}^{(M)} = \sum_{i =1}^{M} a_i \nu_i = \sum_{i=1}^{m} \tilde{a}_i {\tau}_i + \sum_{i=m+1}^{M} \tilde{a}_i \tilde{\nu}_i = \sum_{i=1}^{m} \langle X, \tau_i \rangle \tau_i + \sum_{i=m+1}^{M} \tilde{a}_i \tilde{\nu}_i
\end{equation*}
and we have $\langle \hat{X}^{(M)}, \tau_i \rangle = \langle X, \tau_i \rangle = \tilde{a}_i$ for $i \in \{1, \ldots , m \}$. We next show that $X^{(m)}  = \sum_{i=1}^{m} \langle X, \tau_i \rangle \tau_i$ is also the best {rank-$m$} approximation of $\hat{X}^{(M)}$.
The covariance operator $\mathrm{Cov}(\hat X^{(M)})$ of $\hat X^{(M)}$ is $P\mathcal KP$, where $\mathcal K$ is the covariance operator of $X$ and $P$ the orthogonal projection onto $\operatorname{span}(\nu_1,\ldots,\nu_M)$. For $i\leq m$, $P\tau_i=\tau_i$ by \eqref{cond:span}, so $P\mathcal KP\tau_i=P\mathcal K\tau_i=\pi_i\tau_i$. The space $V'=\operatorname{span}(\tilde\nu_{m+1},\ldots,\tilde\nu_M)$ is the orthogonal complement of $\operatorname{span}(\tau_1,\ldots,\tau_m)$ in $\operatorname{span}(\nu_1,\ldots,\nu_M)$, hence invariant under the self-adjoint operator $P\mathcal KP$, which vanishes on the orthogonal complement of $\operatorname{span}(\nu_1,\ldots,\nu_M)$. It therefore suffices to show
\begin{equation*}
\mathrm{Var}(\langle \hat{X}^{(M)} , f \rangle)=\langle P\mathcal KPf,f\rangle \leq \pi_{m+1}<\pi_m\qquad\text{for every } f\in V' \text{ with }\|f\|=1,
\end{equation*}
because then all eigenvalues of $P\mathcal KP$ other than $\pi_1,\ldots,\pi_m$ are at most $\pi_{m+1}$. 
Since $\{\tau_i\}_{i \geq 1}$ is an orthonormal basis and by the construction of $\tilde{\bm{\nu}}$, for  such $f$ we can represent as {$f$} $= \sum_{i= m+1}^{\infty} \alpha_i \tau_i$ with $\sum_{i=m+1}^{\infty} \alpha_i^2 = 1$. Since $\langle \hat{X}^{(M)}, f\rangle = \langle X ,f\rangle$, we get
\begin{align*}
    \mathrm{Var}(\langle \hat{X}^{(M)} , {f} \rangle) &= \mathrm{Var}(\langle X , {f} \rangle) = \mathrm{Var} \left( \sum_{i= m+1}^{\infty} \alpha_i \langle X, \tau_i \rangle \right) = \sum_{i= m+1}^{\infty} \alpha_i^2 \underbrace{\mathrm{Var} (\langle X, \tau_i \rangle)}_{\leq {\pi_{m+1}}}\leq \sum_{i= m+1}^{\infty} \alpha_i^2\, {\pi_{m+1}} = {\pi_{m+1}},
\end{align*}
where the third equality uses that the scores $\langle X,\tau_i\rangle$ are uncorrelated. 

The final claim follows directly from the definition of $\rsMD$.

\end{proof}

\begin{proof}[Proof of Lemma \ref{lemma:truncation}]
We have
    \begin{align*}
    \rsMD^2 (X|l) &= \sum_{k = 1}^{l} \frac{1}{\pi_k} \langle X - \mu, \eta_k \rangle^2 = \sum_{k = 1}^{l} \frac{1}{\pi_k} \langle X^{(m)} {-\mu}+ R, \eta_k \rangle^2 \\
    &= \sum_{k = 1}^{l} \frac{1}{\pi_k} {\Big\{}\langle X^{(m)}{-\mu}, \eta_k \rangle^2 + \langle R, \eta_k \rangle^2 + 2 \langle X^{(m)}{-\mu}, \eta_k \rangle \langle R, \eta_k \rangle{\Big\}}\\
    &= \sum_{k = 1}^{l} \frac{1}{\pi_k} {\Big\{}\langle X^{(m)}{-\mu}, \eta_k \rangle^2 + \Big\langle \sum_{k^{\prime} = {m} + 1}^{\infty} \beta_{k^{\prime}} \eta_{k^{\prime}}, \eta_k \Big\rangle^2 + 2 \langle X^{(m)}{-\mu}, \eta_k \rangle \Big\langle \sum_{k^{\prime} = {m} + 1}^{\infty} \beta_{k^{\prime}} \eta_{k^{\prime}}, \eta_k \Big\rangle{\Big\}}\\
    &= \sum_{k = 1}^{l} \frac{1}{\pi_k} {\Big\{}\langle X^{(m)}{-\mu}, \eta_k \rangle^2 + \sum_{k^{\prime} = {m} + 1}^{\infty} \beta_{k^{\prime}}^{2} {\underbrace{\langle  \eta_{k^{\prime}}, \eta_k \rangle}_{=0}}^2 + 2 \langle X^{(m)}{-\mu}, \eta_k \rangle \sum_{k^{\prime} = {m} + 1}^{\infty} \beta_{k^{\prime}} \underbrace{\langle  \eta_{k^{\prime}}, \eta_k \rangle}_{=0}{\Big\}}\\
    &= \sum_{k = 1}^{l} \frac{1}{\pi_k} \langle X^{(m)}{-\mu}, \eta_k \rangle^2 =  \rsMD^2 (X^{(m)}|l),
\end{align*}
where we used the orthogonality of the eigenfunctions $\eta_k$ for $k\geq 1$ of the covariance operator of $X$, and, in the last step, that $X^{(m)}$ has mean $\mu$ and covariance operator $f\mapsto\sum_{k\leq m}\pi_k\langle f,\eta_k\rangle\eta_k$, whose leading $m$ eigenpairs are $(\pi_k,\eta_k)$, $k\leq m$.
\end{proof}

\begin{proof}[Proof of Lemma \ref{lemma:fmd_distribution}]
Let $X(s,t)$ be a Gaussian random surface with covariance $\kappa$ with corresponding covariance operator $\mathcal{K}$ and mean $\mu$. We assume {without loss of generality that} $\mu = 0$. The leading $m$ eigenvalues and eigenfunctions of $\mathcal{K}$ are given by $\pi_1\geq\pi_2\geq\cdots\geq \pi_m>0$, and $\eta_1,\dots,\eta_m$, respectively. From e.g. \cite{wang2008karhunen} it follows that $\beta_k=\langle X,\eta_k\rangle\sim\mathcal{N}(0,\pi_k)$, $k=1,\dots,m$, are jointly normal and uncorrelated, hence independent random variables. Denoting  ${Z_k}=\beta_k/\sqrt{\pi_k}\sim\mathcal{N}(0,1)$ to be i.i.d. random variables from standard normal distribution, we can write
$$
\rsMD^2(X|m) = \sum_{k=1}^{m} {Z_k}^2\sim \chi^2_m,
$$
as a sum of $m$ squared independent standard normal random variables.
\end{proof}

\begin{proof}[Proof of Theorem \ref{BigTheoremRS}]

\noindent
\begin{enumerate}
\renewcommand{\labelenumi}{(\roman{enumi})}
    \item $\mu(s,t) = \mathbb{E}(X(s,t)) = \mathbb{E}(\bm{\varphi}^{\prime}(s) \bm{A} \bm{\psi}(t)) = \bm{\varphi}^{\prime}(s) \mathbb{E}(\bm{A}) \bm{\psi}(t) = \bm{\varphi}^{\prime}(s) \bm{M}_{\bm{A}} \bm{\psi}(t).$

    \item %
    We will prove this equivalence in \emph{three parts}. {First}, we will show that if $X(s,t)$ is a separable random surface, hence $\kappa\{(s,t),(s',t')\} = \kappa_1(s,s^{\prime}) \kappa_2(t,t^{\prime})$, then $\mathrm{Cov}(\mathrm{vec}(\bm{A}))$ has a Kronecker product structure, so $\mathrm{Cov}(\mathrm{vec}(\bm{A})) =\bm{\Sigma}^{\operatorname{col}} \otimes \bm{\Sigma}^{\operatorname{row}}$. This result will be necessary for the second part of the proof. Second, we will show that the equivalence of the two statements holds, in other words, how the structure of the covariance function $\kappa$ of our random surface $X(s,t)$ is related to the covariance structure of the coefficient matrix $\bm{A}$. Finally, we will show that the covariance matrices $\bm{\Sigma}^{\operatorname{row}}$ and $\bm{\Sigma}^{\operatorname{col}}$ are positive definite and that the integral operators of $\kappa_1$ and $\kappa_2$ have ranks $M_1$ and $M_2$.

\medskip
\noindent
    For the simplicity of the notation, since all the quantities involved are centered, we will further take $\bm{M}_{\bm{A}} = \bm{0}$.

\medskip
\noindent
So let us \emph{first} assume that $X(s,t)$ is a separable random surface, hence $\kappa\{(s,t),(s',t')\} = \kappa_1(s,s^{\prime}) \kappa_2(t,t^{\prime})$ and we want to show, that $\mathrm{Cov}(\mathrm{vec}(\bm{A}))$ has a Kronecker product structure, which means that there are two matrices $\bm{\Sigma}^{\operatorname{row}}$ and $\bm{\Sigma}^{\operatorname{col}}$ such that $\mathrm{Cov}(\mathrm{vec}(\bm{A})) = \bm{\Sigma}^{\operatorname{col}} \otimes \bm{\Sigma}^{\operatorname{row}}$. We want to emphasize that in the first step of the proof here we just want to show that $\mathrm{Cov}(\mathrm{vec}(\bm{A}))$ \emph{has} a Kronecker product structure, but for now we are not interested in how $\bm{\Sigma}^{\operatorname{row}}$ and $\bm{\Sigma}^{\operatorname{col}}$ look like exactly and what their properties are. This we will examine in more detail in the second step of this proof.

Recall that $\bm{W}_\varphi= \int_{\mathcal{S}} \bm{\varphi}(s) \bm{ \varphi}^{\prime}(s) \mathrm{d}s$ is a positive definite matrix, since the basis functions $\bm{\varphi}(s) = (\varphi_{1}(s), \ldots, \varphi_{M_1}(s))^\prime$ span an $M_1$-dimensional subspace of $L^2(\mathcal{S})$. We then know that there exist $\tilde{m}_1 \in \mathbb{N}$ and $s_1, \ldots,s_{\tilde{m}_1}$ such that the Riemann sum $\frac{1}{\tilde{m}_1} \sum_{i=1}^{\tilde{m}_1} \bm{\varphi}(s_i) \bm{\varphi}^{\prime}(s_i)$, which approximates the integral $\bm{W}_\varphi$, is already a positive definite matrix. This holds, since the eigenvalues depend on the entries of the matrix in a continuous manner and $\bm{W}_\varphi$ only has strict positive eigenvalues since it is positive definite. Therefore we can then choose $M_1$ linearly independent vectors in $\{\bm{\varphi}(s_i): i = 1, \ldots ,\tilde{m}_1\}$. Without loss of generality, we assume that these are $\bm{\varphi}(s_1), \ldots \bm{\varphi}(s_{M_1})$. For $\bm{W}_\psi= \int_{\mathcal{T}} \bm{\psi}(t) \bm{ \psi}^{\prime}(t) \mathrm{d}t$ we get the same result for the basis functions $\bm{\psi}(t) = (\psi_{1}(t), \ldots, \psi_{M_2}(t))^\prime$ and {without loss of generality} we can find $M_2$ linearly independent vectors $\bm{\psi}(t_1), \ldots \bm{\psi}(t_{M_2})$. This means the two matrices
\begin{align*}
\bm{D}_1 :=\left(\begin{array}{ccc}
\varphi_{1}\left(s_1\right) & \cdots & \varphi_{1}\left(s_{M_1}\right) \\
\vdots & \ddots & \vdots \\
\varphi_{M_1}\left(s_1\right) & \cdots & \varphi_{M_1}\left(s_{M_1}\right)
\end{array}\right), \qquad 
\bm{D}_2 :=\left(\begin{array}{ccc}
\psi_{1}\left(t_1\right) & \cdots & \psi_{1}\left(t_{M_2}\right) \\
\vdots & \ddots & \vdots \\
\psi_{M_2}\left(t_1\right) & \cdots & \psi_{M_2}\left(t_{M_2}\right)
\end{array}\right) 
\end{align*}
are both {nonsingular}. We can now as well define the evaluation matrix $\bm{X}$, which is our random surface $X(s,t)$ evaluated on given space and time points, hence
\begin{align}
\label{eq:evaluationmatrix}
\bm{X}:=\left(\begin{array}{ccc}
X\left(s_1,t_1\right) & \cdots & X\left(s_1,t_{M_2}\right) \\
\vdots & \ddots & \vdots \\
X\left(s_{M_1},t_1\right) & \cdots & X\left(s_{M_1}, t_{M_2}\right)
\end{array}\right) \in \mathbb{R}^{M_1 \times M_2}.
\end{align}
Since $X(s,t) = \bm{\varphi}^{\prime}(s) \bm{A} \bm{\psi}(t)$, it follows that $\bm{X} = \bm{D}_1^{\prime} \bm{A} \bm{D}_2.$ Since we showed both $\bm{D}_1$ and $\bm{D}_2$ are {nonsingular} it holds that
\begin{equation}
\label{eq:reprA}
    (\bm{D}_1^{\prime})^{-1} \bm{X} (\bm{D}_2)^{-1} = \bm{A}.
\end{equation}
We will now show that $\mathrm{Cov}(\mathrm{vec}(\bm{X}))$ has a Kronecker product structure and by the representation above it will quickly follow that $\mathrm{Cov}(\mathrm{vec}(\bm{A}))$ has a Kronecker product structure as well. If we look at the covariance of two different entries of $\bm{X}$ we get $\mathrm{Cov}(X(s_i,t_j),X(s_{i^{\prime}}, t_{j^{\prime}})) = \kappa\{(s_i,t_j),(s_{i'},t_{j'})\} = \kappa_1(s_i,s_{i^{\prime}}) \kappa_2(t_j,t_{j^{\prime}})$, since we assumed $X(s,t)$ is a separable process. This means that the covariance between the entries of $\bm{X}$ depends on the covariance between the rows and the covariance between the columns separately. This is exactly the characterization of the Kronecker product structure of the covariance of the vectorization of $\bm{X}$. Therefore, we already have that $
\mathrm{Cov}(\mathrm{vec}(\bm{X})) = \bm{\tilde{\Sigma}}^{\operatorname{col}} \otimes \bm{\tilde{\Sigma}}^{\operatorname{row}}
$ for
\begin{align*}
\bm{\tilde{\Sigma}}^{\operatorname{row}} :=\left(\begin{array}{ccc}
\kappa_{1}\left(s_1, s_1\right) & \cdots & \kappa_{1}\left(s_1,s_{M_1}\right) \\
\vdots & \ddots & \vdots \\
\kappa_{1}\left(s_{{M_1}}, s_{{1}}\right) & \cdots & \kappa_1\left(s_{M_1},s_{M_1}\right)
\end{array}\right), \quad
\bm{\tilde{\Sigma}}^{\operatorname{col}} :=\left(\begin{array}{ccc}
\kappa_{2}\left(t_1, t_1\right) & \cdots & \kappa_{2}\left(t_1,t_{M_2}\right) \\
\vdots & \ddots & \vdots \\
\kappa_{2}\left(t_{{M_2}}, t_{{1}}\right) & \cdots & \kappa_2\left(t_{M_2},t_{M_2}\right)
\end{array}\right).
\end{align*}

Since $\mathrm{vec}(\bm{A}) = \mathrm{vec}((\bm{D}_1^{\prime})^{-1} \bm{X} (\bm{D}_2)^{-1}) = ((\bm{D}_2^{\prime})^{-1} \otimes (\bm{D}_1^{\prime})^{-1}) \mathrm{vec}(\bm{X})$, and $\bm{D}_1$ and $\bm{D}_2$ are non-random it holds that
\begin{align*}
    \mathrm{Cov}(\mathrm{vec}(\bm{A})) &= \mathrm{Cov}(((\bm{D}_2^{\prime})^{-1} \otimes (\bm{D}_1^{\prime})^{-1}) \mathrm{vec}(\bm{X})) \\
    &= ((\bm{D}_2^{\prime})^{-1} \otimes (\bm{D}_1^{\prime})^{-1}) (\bm{\tilde{\Sigma}}^{\operatorname{col}} \otimes \bm{\tilde{\Sigma}}^{\operatorname{row}}) ((\bm{D}_2)^{-1} \otimes (\bm{D}_1)^{-1}) \\
    &= \underbrace{((\bm{D}_2^{\prime})^{-1} \bm{\tilde{\Sigma}}^{\operatorname{col}} (\bm{D}_2)^{-1})}_{=: \bm{\Sigma}^{\operatorname{col}}} \otimes \underbrace{((\bm{D}_1^{\prime})^{-1} \bm{\tilde{\Sigma}}^{\operatorname{row}} (\bm{D}_1)^{-1})}_{=: \bm{\Sigma}^{\operatorname{row}}} = \bm{\Sigma}^{\operatorname{col}} \otimes \bm{\Sigma}^{\operatorname{row}}.
\end{align*}
Thus, we have shown that if $X(s,t)$ is a separable random surface, hence $\kappa\{(s,t),(s',t')\} = \kappa_1(s,s^{\prime}) \kappa_2(t,t^{\prime})$ , then $\mathrm{Cov}(\mathrm{vec}(\bm{A}))$ has a Kronecker product structure.

Let us now assume $\bm{A}$ has a matrix-variate distribution with covariance $\mathrm{Cov}(\mathrm{vec}(\bm{A})) = \bm{\Sigma}^{\operatorname{col}} \otimes \bm{\Sigma}^{\operatorname{row}}$ and that it holds $\bm{\varphi}^\prime(s) \bm{\Sigma}^{\operatorname{row}} \bm{\varphi}(s^{\prime}) = \kappa_1(s, s^{\prime})$ and $\bm{\psi}^\prime(t) \bm{\Sigma}^{\operatorname{col}} \bm{\psi}(t^{\prime}) = \kappa_2(t, t^{\prime})$. Note that a priori, $\kappa_1(s, s^{\prime})$ and $\kappa_2(t, t^{\prime})$ are just some deterministic functions depending on $(s, s^{\prime})$ and $(t, t^{\prime})$, respectively. We want to show now that $X(s,t)$ has a separable covariance structure which has the form $\kappa\{(s,t),(s',t')\} = \kappa_1(s,s^{\prime}) \kappa_2(t,t^{\prime})$.

We start by looking at the distribution of $\bm{A} \bm{\psi}(t) \in \mathbb{R}^{M_1}, t \in \mathcal{T}$. $\bm{A} \bm{\psi}(t)$ is a vector, so it holds that
\begin{align*}
    \bm{A} \bm{\psi}(t) = \mathrm{vec}(\bm{A}\bm{\psi}(t)) = \mathrm{vec}(\bm{\mathit{I}}_{M_1} \bm{A}\bm{\psi}(t)) = (\bm{\psi}^{\prime}(t) \otimes \bm{\mathit{I}}_{M_1}) \mathrm{vec}(\bm{A}).
\end{align*}
Since $\bm{\psi}(t)$ is non-random and we assume $\mathrm{Cov}(\mathrm{vec}(\bm{A})) = \mathbb{E}(\mathrm{vec}(\bm{A}) (\mathrm{vec}(\bm{A}))^{\prime}) = \bm{\Sigma}^{\operatorname{col}} \otimes \bm{\Sigma}^{\operatorname{row}}$, we have that for $t, t^{\prime} \in \mathcal{T}$ it holds that
\begin{align}\label{eq:distrApsi} 
    \mathbb{E}(\bm{A} \bm{\psi}(t) \bm{\psi}^{\prime}(t^{\prime}) \bm{A}^{\prime}) &= \mathbb{E}(\bm{A} \bm{\psi}(t)(\bm{A} \bm{\psi}(t^{\prime}))^{\prime}) = \mathbb{E}(\mathrm{vec}(\bm{A}\bm{\psi}(t)) (\mathrm{vec}(\bm{A}\bm{\psi}(t^{\prime})))^{\prime})  \\
    &= \mathbb{E}((\bm{\psi}^{\prime}(t) \otimes \bm{\mathit{I}}_{M_1}) \mathrm{vec}(\bm{A}) ((\bm{\psi}^{\prime}(t^{\prime}) \otimes \bm{\mathit{I}}_{M_1}) \mathrm{vec}(\bm{A}))^{\prime}) \nonumber \\
    &= (\bm{\psi}^{\prime}(t) \otimes \bm{\mathit{I}}_{M_1}) \mathbb{E} (\mathrm{vec}(\bm{A})  (\mathrm{vec} (\bm{A}))^{\prime}) (\bm{\psi}(t^{\prime}) \otimes \bm{\mathit{I}}_{M_1}) \nonumber \\
    &= (\bm{\psi}^{\prime}(t) \otimes \bm{\mathit{I}}_{M_1}) (\bm{\Sigma}^{\operatorname{col}} \otimes \bm{\Sigma}^{\operatorname{row}}) (\bm{\psi}(t^{\prime}) \otimes \bm{\mathit{I}}_{M_1}) \nonumber \\
    &= \underbrace{(\bm{\psi}^{\prime}(t) \bm{\Sigma}^{\operatorname{col}} \bm{\psi}(t^{\prime}))}_{\in \mathbb{R}} \otimes (\bm{\mathit{I}}_{M_1} \bm{\Sigma}^{\operatorname{row}} \bm{\mathit{I}}_{M_1}) = \bm{\psi}^{\prime}(t) \bm{\Sigma}^{\operatorname{col}} \bm{\psi}(t^{\prime}) \bm{\Sigma}^{\operatorname{row}}. \nonumber
\end{align}
Now using \eqref{eq:distrApsi} we get
\begin{align}\label{eq:separab}
    \kappa\{(s,t),(s',t')\} &= \mathrm{Cov}(X(s,t),X(s^{\prime},t^{\prime})) = \mathbb{E}(X(s,t) X(s^{\prime},t^{\prime}))  = \mathbb{E}(\bm{\varphi}^{\prime}(s) \bm{A} \bm{\psi}(t) {\bm{\varphi}^{\prime}(s^{\prime}) \bm{A} \bm{\psi}(t^{\prime})})  \\
    &= \mathbb{E}(\bm{\varphi}^{\prime}(s) \bm{A} \bm{\psi}(t) \bm{\psi}^{\prime}(t^{\prime}) \bm{A}^{{\prime}} \bm{\varphi}(s^{\prime})) \nonumber = \bm{\varphi}^{\prime}(s) \mathbb{E} (\bm{A} \bm{\psi}(t) \bm{\psi}^{\prime}(t^{\prime}) \bm{A}^{{\prime}} )\bm{\varphi}(s^{\prime}) \nonumber \\
    &= \bm{\varphi}^{\prime}(s) \underbrace{\bm{\psi}^{\prime}(t) \bm{\Sigma}^{\operatorname{col}} \bm{\psi}(t^{\prime})}_{\in \mathbb{R}} \bm{\Sigma}^{\operatorname{row}}\bm{\varphi}(s^{\prime}) \nonumber = \underbrace{\bm{\varphi}^{\prime}(s) \bm{\Sigma}^{\operatorname{row}}\bm{\varphi}(s^{\prime})}_{= \kappa_1(s, s^{\prime})} \underbrace{\bm{\psi}^{\prime}(t) \bm{\Sigma}^{\operatorname{col}} \bm{\psi}(t^{\prime})}_{= \kappa_2(t, t^{\prime})} \nonumber \\
    &= \kappa_1(s, s^{\prime}) \kappa_2(t, t^{\prime}).\nonumber
\end{align}
This means we have shown that $X(s,t)$ has a separable covariance structure with $\kappa\{(s,t),(s',t')\} = \kappa_1(s, s^{\prime}) \kappa_2(t, t^{\prime})$. Now the other direction of the proof follows from what we have already shown: we assume $X(s,t)$ has a separable covariance structure with $\kappa\{(s,t),(s',t')\} = \kappa_1(s, s^{\prime}) \kappa_2(t, t^{\prime})$. We already showed in the first part of the proof that $\mathrm{Cov}(\mathrm{vec}(\bm{A})) = \bm{\Sigma}^{\operatorname{col}} \otimes \bm{\Sigma}^{\operatorname{row}}$, for some matrices $\bm{\Sigma}^{\operatorname{row}} \in \mathbb{R}^{M_1 \times M_1}$ and $\bm{\Sigma}^{\operatorname{col}} \in \mathbb{R}^{M_2 \times M_2}$. What is left to show is that $\bm{\varphi}^\prime(s) \bm{\Sigma}^{\operatorname{row}} \bm{\varphi}(s^{\prime}) = \kappa_1(s, s^{\prime})$ and $\bm{\psi}^\prime(t) \bm{\Sigma}^{\operatorname{col}} \bm{\psi}(t^{\prime}) = \kappa_2(t, t^{\prime})$ holds for every $s,s^{\prime} \in \mathcal{S}, t,t^{\prime} \in \mathcal{T}$, up to reciprocal rescaling. The first six lines of \eqref{eq:separab} hold for every Kronecker covariance, so $\kappa_1(s,s')\kappa_2(t,t')=\{\bm\varphi'(s)\bm\Sigma^{\rm row}\bm\varphi(s')\}\{\bm\psi'(t)\bm\Sigma^{\rm col}\bm\psi(t')\}$ for all arguments. Fixing {$t=t'$ with $\kappa_2(t,t)>0$} shows that $\bm\varphi'\bm\Sigma^{\rm row}\bm\varphi=c\,\kappa_1$ for some $c>0$, and then $\bm\psi'\bm\Sigma^{\rm col}\bm\psi=c^{-1}\kappa_2$. Replacing $(\bm\Sigma^{\rm row},\bm\Sigma^{\rm col})$ by $(c^{-1}\bm\Sigma^{\rm row},c\,\bm\Sigma^{\rm col})$, which leaves their Kronecker product unchanged, gives equality.

Moving on to the third part of this proof, the matrices $\bm{\tilde\Sigma}^{\operatorname{row}}$ and $\bm{\tilde\Sigma}^{\operatorname{col}}$ are positive semi-definite, because $\kappa_1$ and $\kappa_2$ are covariance kernels, and hence so are $\bm{\Sigma}^{\operatorname{row}}$ and $\bm{\Sigma}^{\operatorname{col}}$. Since their Kronecker product $\mathrm{Cov}(\mathrm{vec}(\bm{A}))$ is nonsingular by assumption, both are positive definite. Finally, the integral operator with kernel $\bm\varphi'(s)\bm\Sigma^{\rm row}\bm\varphi(s')$ maps $\bm b'\bm\varphi$ to $\bm\varphi'\bm\Sigma^{\rm row}\bm W_\varphi\bm b$, and its range lies in $\operatorname{span}(\bm\varphi)$; since $\bm\Sigma^{\rm row}\bm W_\varphi$ is nonsingular, its rank is $M_1$. The same argument applies to $\kappa_2$.

\item We assume $X(s,t)$ is a Gaussian random surface  with separable covariance, hence every finite dimensional realization of $X(s,t)$ has a  multivariate normal distribution. We next show that  $\bm{A} \sim \mathcal{MN}(\bm{M}_{\bm{A}},\bm{\Sigma}^{\operatorname{row}},\bm{\Sigma}^{\operatorname{col}})$ follows a matrix normal distribution with mean $\bm{M}_{\bm{A}}$ and positive definite covariances $\bm{\Sigma}^{\operatorname{row}}$ and $\bm{\Sigma}^{\operatorname{col}}$ as in (ii).

\medskip
\noindent
We look at the evaluation matrix $\bm{X}$ \eqref{eq:evaluationmatrix}, which we defined in part (ii) of the proof. Since $X(s,t)$ is a Gaussian random surface, $\bm{X}$ has a  multivariate normal distribution, and by the first part of (ii) its covariance has Kronecker structure. Since we showed in \eqref{eq:reprA} that we can express the coefficient matrix $\bm{A}$ as $\bm{A} = (\bm{D}_1^{\prime})^{-1} \bm{X} (\bm{D}_2)^{-1},$
it follows immediately that $\bm{A}$ follows a matrix normal distribution, since both $(\bm{D}_1^{\prime})^{-1}$ and $(\bm{D}_2)^{-1}$ are {nonsingular} matrices. Now part (ii) tells us both that $X(s,t)$ has a separable covariance structure and gives us the mean matrix $\bm{M}_{\bm{A}}$ and the row and column covariance matrices $\bm{\Sigma}^{\operatorname{row}}$ and $\bm{\Sigma}^{\operatorname{col}},$ respectively. Conversely, if $\bm A$ is matrix normal, every finite collection of values $X(s,t)=\bm\varphi'(s)\bm A\bm\psi(t)$ is a linear function of $\operatorname{vec}(\bm A)$ and hence multivariate normal, so $X$ is Gaussian, and its covariance is separable by (ii).

\end{enumerate}
\end{proof}

\begin{proof}[Proof of Theorem \ref{BigTheoremRS2}]
By Theorem~\ref{BigTheoremRS} (ii), $\tilde X$ has a separable covariance with factors $\kappa_1(s,s')=\bm\varphi'(s)\bm\Sigma^{\rm row}\bm\varphi(s')$ and $\kappa_2(t,t')=\bm\psi'(t)\bm\Sigma^{\rm col}\bm\psi(t')$, up to reciprocal rescaling, which cancels in all products $\tilde\lambda_i\tilde\gamma_j$ below. Let $({\tilde\lambda_1},{\tilde\xi_1}),\dots,({\tilde\lambda_{M_1}},{\tilde\xi_{M_1}})$, ${\tilde\lambda_1}\geq\cdots \geq{\tilde\lambda_{M_1}}>0$  be the eigenpairs of $\mathcal{K}_1$, where $\mathcal{K}_1$ is the covariance operator corresponding to $\kappa_1$. This means that for every $s \in \mathcal{S}$ it holds that
\begin{equation}\label{eq:Lemma iii_1}
\mathcal{K}_1 \tilde\xi_i(s)=\int_{\mathcal{S}} \kappa_1(s,s^{\prime}) \tilde\xi_i(s^{\prime}) \mathrm{d} s^{\prime}=\tilde\lambda_i \tilde\xi_i(s), \quad i=1, \ldots, M_1.
\end{equation}
Since the range of $\mathcal K_1$ lies in $\operatorname{span}(\bm\varphi)$, which has dimension $M_1$, and $\mathcal K_1$ has rank $M_1$ by Theorem~\ref{BigTheoremRS} (ii)%
\begin{equation}\label{eq:Lemma iii_2}
\tilde\xi_i(s) = \bm{b}^{\prime}_i\bm{\varphi}(s), \quad \bm{b}_i \in \mathbb{R}^{M_1}, \ i = 1, \ldots , M_1.
\end{equation}
Now using  \eqref{eq:Lemma iii_1} and \eqref{eq:Lemma iii_2} it holds that for every $i =1, \ldots, M_1$,
\begin{align}\label{eq:Lemma iii_3}
    \int_{\mathcal{S}} \kappa_1(s,s^{\prime}) \tilde\xi_i(s^{\prime}) \mathrm{d} s^{\prime}=\tilde\lambda_i \tilde\xi_i(s) &\iff \int_{\mathcal{S}} \bm{\varphi}^{\prime}(s) \bm{\Sigma}^{\operatorname{row}} \bm{\varphi}(s^{\prime}) \tilde\xi_i(s^{\prime}) \mathrm{d} s^{\prime}=\tilde\lambda_i \tilde\xi_i(s) \nonumber \\
    & \iff  \bm{\varphi}^{\prime}(s) \bm{\Sigma}^{\operatorname{row}} \int_{\mathcal{S}} \bm{\varphi}(s^{\prime}) \tilde\xi_i(s^{\prime}) \mathrm{d} s^{\prime}=\tilde\lambda_i \tilde\xi_i(s) \nonumber \\
    & \iff  \bm{\varphi}^{\prime}(s) \bm{\Sigma}^{\operatorname{row}} \left(\int_{\mathcal{S}} \bm{\varphi}(s^{\prime})  \bm{\varphi}^{\prime}(s^{\prime}) \mathrm{d} s^{\prime} \right) \bm{b}_i =\tilde\lambda_i \bm{\varphi}^{\prime}(s) \bm{b}_i \nonumber \\
    &\iff  \bm{\varphi}^{\prime}(s) \bm{\Sigma}^{\operatorname{row}} \bm{W}_\varphi \bm{b}_i = \bm{\varphi}^{\prime}(s) \tilde\lambda_i  \bm{b}_i,
\end{align}
with $\bm{W}_\varphi = \int_{\mathcal{S}} \bm{\varphi}(s) \bm{ \varphi}^{\prime}(s) \mathrm{d}s$ positive definite and symmetric as we have seen in part (ii) of the proof of Theorem \ref{BigTheoremRS}. Since \eqref{eq:Lemma iii_3} holds for every $s \in \mathcal{S}$ and the entries of $\bm\varphi$ are linearly independent, we obtain
\begin{equation}\label{eq:Lemma iii_4}
\bm{\Sigma}^{\operatorname{row}} \bm{W}_\varphi \bm{b}_i = \tilde\lambda_i  \bm{b}_i \iff \bm{W}^{1/2}_\varphi \bm{\Sigma}^{\operatorname{row}} \bm{W}^{1/2}_\varphi \bm{u}_i = \tilde\lambda_i  \bm{u}_i,
\end{equation}
where $\bm{u}_i=\bm{W}^{1/2}_\varphi\bm{b}_i$, $i=1,\dots,M_1$. In \eqref{eq:Lemma iii_4} we immediately see that $(\tilde\lambda_i, \bm{u}_i)$ are eigenpairs of the matrix $\bm{W}^{1/2}_\varphi \bm{\Sigma}^{\operatorname{row}} \bm{W}^{1/2}_\varphi$, and the $\bm u_i$ are orthonormal, because $\langle\tilde\xi_i,\tilde\xi_{i'}\rangle=\bm b_i'\bm W_\varphi\bm b_{i'}=\bm u_i'\bm u_{i'}$. In particular, the eigenvectors $\bm b_i$ of $\bm\Sigma^{\rm row}\bm W_\varphi$ are normalized as in Theorem~\ref{BigTheoremRS2}. The spectral theorem or eigendecomposition then gives us
\begin{align*}
\bm{W}^{1/2}_\varphi \bm{\Sigma}^{\operatorname{row}} \bm{W}^{1/2}_\varphi = \sum_{i=1}^{M_1} \tilde\lambda_i \bm{u}_i \bm{u}_i^{\prime} = \bm{W}^{1/2}_\varphi \left( \sum_{i=1}^{M_1} \tilde\lambda_i \bm{b}_i \bm{b}_i^{\prime} \right) \bm{W}^{1/2}_\varphi \iff \bm{\Sigma}^{\operatorname{row}} = \sum_{i=1}^{M_1} \tilde\lambda_i \bm{b}_i \bm{b}_i^{\prime}.
\end{align*}
Moreover,
\begin{align}
\bm{W}^{-1/2}_\varphi (\bm{\Sigma}^{\operatorname{row}})^{-1} \bm{W}^{-1/2}_\varphi &= (\bm{W}^{1/2}_\varphi \bm{\Sigma}^{\operatorname{row}} \bm{W}^{1/2}_\varphi)^{-1} =  \sum_{i=1}^{M_1} \frac{1}{\tilde\lambda_i} \bm{u}_i \bm{u}_i^{\prime} \nonumber = \bm{W}^{1/2}_\varphi \left( \sum_{i=1}^{M_1} \frac{1}{\tilde\lambda_i} \bm{b}_i \bm{b}_i^{\prime} \right) \bm{W}^{1/2}_\varphi \nonumber \\
&\iff (\bm{\Sigma}^{\operatorname{row}})^{-1} = \bm{W}_\varphi \left( \sum_{i=1}^{M_1} \frac{1}{\tilde\lambda_i} \bm{b}_i \bm{b}_i^{\prime} \right) \bm{W}_\varphi.
\label{eq:inv_eigen}
\end{align}
In the same way let $({\tilde\gamma_1},{\tilde\zeta_1}),\dots,({\tilde\gamma_{M_2}},{\tilde\zeta_{M_2}})$, ${\tilde\gamma_1}\geq\cdots \geq {\tilde\gamma_{M_2}}>0$  be the eigenpairs of ${\mathcal K_2}$ and we express
\begin{equation*}
\tilde\zeta_j(t) = \bm{c}^{\prime}_j\bm{\psi}(t), \quad \bm{c}_j \in \mathbb{R}^{M_2}, \ j = 1, \ldots , M_2.
\end{equation*}
Similarly with $\bm{W}_\psi = \int_{\mathcal{T}} \bm{\psi}(t) \bm{ \psi}^{\prime}(t) \mathrm{d}t$ we get
\begin{align}
    \bm{\Sigma}^{\operatorname{col}} = \sum_{j=1}^{M_2} \tilde\gamma_j \bm{c}_j \bm{c}_j^{\prime} \quad \text{and} \quad (\bm{\Sigma}^{\operatorname{col}})^{-1} = \bm{W}_\psi \left( \sum_{j=1}^{M_2} \frac{1}{\tilde\gamma_j} \bm{c}_j \bm{c}_j^{\prime} \right) \bm{W}_\psi.
    \label{eq:inv_eigen_2}
\end{align}

Looking at the scalar product from the functional Mahalanobis distance we also have, with $\tilde\mu=\bm\varphi'\bm M_{\bm A}\bm\psi$ by Theorem~\ref{BigTheoremRS}(i),
\begin{align}\label{eq:fmd_ref}
    \langle {\tilde X - \tilde\mu}, \tilde\xi_i \tilde\zeta_j \rangle &= \langle \bm{\varphi}^{\prime} (\bm{A}- \bm{M}_{\bm{A}}) \bm{\psi}, \bm{\psi} ^{\prime} \bm{c}_j \bm{b}_i^{\prime} \bm{\varphi}\rangle = \int_{\mathcal{S}} \int_{\mathcal{T}} \bm{\varphi}^{\prime} (s)(\bm{A}- \bm{M}_{\bm{A}}) \bm{\psi} (t) \bm{\psi} ^{\prime}(t) \bm{c}_j \bm{b}_i^{\prime} \bm{\varphi}(s) \ \mathrm{d}s   \mathrm{d}t  \\
    &= \int_{\mathcal{S}} \bm{\varphi}^{\prime} (s)(\bm{A}- \bm{M}_{\bm{A}}) \underbrace{\int_{\mathcal{T}} \bm{\psi} (t) \bm{\psi} ^{\prime}(t) \ \mathrm{d}t}_{\bm{W}_\psi}\ \bm{c}_j \bm{b}_i^{\prime} \bm{\varphi}(s) \ \mathrm{d}s \nonumber = \int_{\mathcal{S}}  \underbrace{\bm{\varphi}^{\prime} (s)(\bm{A}- \bm{M}_{\bm{A}}) \bm{W}_\psi\ \bm{c}_j}_{\in \mathbb{R}} \underbrace{\bm{b}_i^{\prime} \bm{\varphi}(s)}_{\in \mathbb{R}} \ \mathrm{d}s \nonumber \\
     &=  \bm{b}_i^{\prime} \underbrace{\int_{\mathcal{S}} \bm{\varphi}(s) \bm{\varphi}^{\prime} (s) \ \mathrm{d}s}_{\bm{W}_\varphi} \ (\bm{A}- \bm{M}_{\bm{A}}) \bm{W}_\psi\ \bm{c}_j \nonumber = \bm{b}_i^{\prime} \bm{W}_\varphi \ (\bm{A}- \bm{M}_{\bm{A}}) \bm{W}_\psi\ \bm{c}_j. \nonumber
\end{align}

(i) By Section~\ref{subsec:sepRS}, the eigenpairs of the covariance operator of $\tilde X$ are $(\tilde\lambda_i\tilde\gamma_j,\tilde\xi_i\otimes\tilde\zeta_j)$. Hence, by definition of $\rsMD(\tilde X|m_1,m_2)$ in \eqref{eq:fctMDrs} and \eqref{eq:fmd_ref},
\begin{equation*}
\rsMD^2(\tilde X|m_1,m_2)=\sum_{i=1}^{m_1}\sum_{j=1}^{m_2}\frac{(\bm b_i'\bm W_\varphi\bm\Delta\bm W_\psi\bm c_j)^2}{\tilde\lambda_i\tilde\gamma_j}
=\big\|\bm\Lambda_{m_1}^{-1/2}\bm B_{m_1}'\bm W_\varphi\bm\Delta\bm W_\psi\bm C_{m_2}\bm\Gamma_{m_2}^{-1/2}\big\|_F^2,
\end{equation*}
because $(\tilde\lambda_i\tilde\gamma_j)^{-1/2}\bm b_i'\bm W_\varphi\bm\Delta\bm W_\psi\bm c_j$ is the $(i,j)$ entry of the matrix in the norm.

(ii) Using \eqref{eq:inv_eigen}, \eqref{eq:inv_eigen_2} and \eqref{eq:fmd_ref}, for $m_1=M_1$ and $m_2=M_2$, we finally get
\begin{align*}
\rsMD^2(\tilde X|M_1,M_2)
&=\sum_{i=1}^{{M_1}} \sum_{j=1}^{{M_2}} \frac{1}{{\tilde\lambda_i}} \frac{1}{{\tilde\gamma_j}}\langle {\tilde X - \tilde\mu}, \tilde\xi_i \tilde\zeta_j \rangle ^2 =\sum_{i=1}^{M_1} \sum_{j=1}^{M_2} \frac{1}{\tilde\lambda_i} \frac{1}{\tilde\gamma_j}\langle \tilde X - \tilde\mu, \tilde\xi_i \tilde\zeta_j \rangle \langle \tilde X - \tilde\mu, \tilde\xi_i \tilde\zeta_j \rangle \\
&= \sum_{i=1}^{M_1} \sum_{j=1}^{M_2} \frac{1}{\tilde\lambda_i} \frac{1}{\tilde\gamma_j} \bm{b}_i^{\prime} \bm{W}_\varphi \ (\bm{A}- \bm{M}_{\bm{A}}) \bm{W}_\psi\ \bm{c}_j \ \bm{c}_j^{\prime} \bm{W}_\psi  \ (\bm{A}- \bm{M}_{\bm{A}})^{\prime} \bm{W}_\varphi\ \bm{b}_i \\
&= \sum_{i=1}^{M_1}  \frac{1}{\tilde\lambda_i}  \bm{b}_i^{\prime} \bm{W}_\varphi \ (\bm{A}- \bm{M}_{\bm{A}}) \underbrace{\bm{W}_\psi\ \left( \sum_{j=1}^{M_2} \frac{1}{\tilde\gamma_j} \bm{c}_j \ \bm{c}_j^{\prime} \right)\bm{W}_\psi}_{= (\bm{\Sigma}^{\text{col}})^{-1}}  \ (\bm{A}- \bm{M}_{\bm{A}})^{\prime} \bm{W}_\varphi\ \bm{b}_i \\
&= \sum_{i=1}^{M_1}  \frac{1}{\tilde\lambda_i} \text{tr}( \bm{b}_i^{\prime} \bm{W}_\varphi \ (\bm{A}- \bm{M}_{\bm{A}}) (\bm{\Sigma}^{\text{col}})^{-1} \ (\bm{A}- \bm{M}_{\bm{A}})^{\prime} \bm{W}_\varphi\ \bm{b}_i) \\
&= \sum_{i=1}^{M_1}  \frac{1}{\tilde\lambda_i} \text{tr}( (\bm{\Sigma}^{\text{col}})^{-1} \ (\bm{A}- \bm{M}_{\bm{A}})^{\prime} \bm{W}_\varphi\ \bm{b}_i \bm{b}_i^{\prime} \bm{W}_\varphi (\bm{A}- \bm{M}_{\bm{A}})) \\
&= \text{tr}( (\bm{\Sigma}^{\text{col}})^{-1} \ (\bm{A}- \bm{M}_{\bm{A}})^{\prime} \underbrace{ \bm{W}_\varphi\ \left( \sum_{i=1}^{M_1}  \frac{1}{\tilde\lambda_i} \bm{b}_i \bm{b}_i^{\prime} \right) \bm{W}_\varphi}_{= (\bm{\Sigma^{\text{row}}})^{-1}} (\bm{A}- \bm{M}_{\bm{A}}) ) \\
&= \text{tr}( (\bm{\Sigma}^{\text{col}})^{-1} \ (\bm{A}- \bm{M}_{\bm{A}})^{\prime} (\bm{\Sigma^{\text{row}}})^{-1} (\bm{A}- \bm{M}_{\bm{A}}))  = \operatorname{MMD}^2(\bm{A}).
\end{align*}

(iii) Let $P_1$ and $P_2$ be the orthogonal projections onto $\operatorname{span}(\bm\varphi)$ and $\operatorname{span}(\bm\psi)$. Then $\tilde X=(P_1\otimes P_2)X$ has mean $(P_1\otimes P_2)\mu$ and covariance operator $(P_1\mathcal K_1P_1)\otimes(P_2\mathcal K_2P_2)$, where now $\mathcal K_1,\mathcal K_2$ are the operators of $X$. Lemma~\ref{lemma:fMD_equality}, applied on $L^2(\mathcal S)$ to a centered process with covariance operator $\mathcal K_1$ and an orthonormal basis whose first $M_1$ elements span $\operatorname{span}(\bm\varphi)$, shows under Assumption~\ref{ass:span2} that the leading $m_1$ eigenpairs of $P_1\mathcal K_1P_1$ are $(\lambda_i,\xi_i)$, $i\leq m_1$; likewise, the leading $m_2$ eigenpairs of $P_2\mathcal K_2P_2$ are $(\gamma_j,\zeta_j)$. Since $\xi_i\otimes\zeta_j$ lies in the range of $P_1\otimes P_2$, $\langle\tilde X-\tilde\mu,\xi_i\otimes\zeta_j\rangle=\langle X-\mu,\xi_i\otimes\zeta_j\rangle$, and both distances equal $\sum_{i\leq m_1}\sum_{j\leq m_2}\langle X-\mu,\xi_i\otimes\zeta_j\rangle^2/(\lambda_i\gamma_j)$.
\end{proof}

\begin{proof}[Proof of Proposition~\ref{prop:misspec}]
Write ${\tilde{\bm\Sigma}}={\tilde{\bm C}}\otimes{\tilde{\bm R}}$. The population MMLE satisfies the estimating
equations \citep{Dutilleul1999}
\[
    {\tilde{\bm R}}=\frac{1}{M_2}\,\mathbb E\{\bm\Delta{\tilde{\bm C}}^{-1}\bm\Delta'\},\qquad
    {\tilde{\bm C}}=\frac{1}{M_1}\,\mathbb E\{\bm\Delta'{\tilde{\bm R}}^{-1}\bm\Delta\}.
\]

(i) Since ${\tilde D}^2=\operatorname{tr}({\tilde{\bm R}}^{-1}\bm\Delta{\tilde{\bm C}}^{-1}\bm\Delta')$, multiplying the
first equation by ${\tilde{\bm R}}^{-1}$ and taking traces gives $M_1=M_2^{-1}\mathbb E({\tilde D}^2)$, that is,
$\mathbb E({\tilde D}^2)=M_1M_2$.

(ii) If $\operatorname{vec}(\bm\Delta)$ is Gaussian, then
$\bm w={\tilde{\bm\Sigma}}^{-1/2}\operatorname{vec}(\bm\Delta)\sim\mathcal N(\bm 0,{\tilde{\bm\Sigma}}^{-1/2}\bm\Sigma{\tilde{\bm\Sigma}}^{-1/2})$
and ${\tilde D}^2=\bm w'\bm w$. With ${\tilde{\bm\Sigma}}^{-1/2}\bm\Sigma{\tilde{\bm\Sigma}}^{-1/2}=\bm U\operatorname{diag}(\nu_k)\bm U'$
and $\bm U$ orthogonal, the entries of $\bm U'\bm w$ are independent $\mathcal N(0,\nu_k)$, so
${\tilde D}^2=\|\bm U'\bm w\|^2\sim\sum_k\nu_kZ_k^2$, where $Z_k$ are independent standard normal.  $\operatorname{Var}({\tilde D}^2)=\sum_k\nu_k^2\mathrm{Var}(Z_k^2)=2\sum_k\nu_k^2=2M_1M_2+2\sum_k(\nu_k-1)^2\geq 2M_1M_2$, where the third equality holds as $\sum_k\nu_k=\mathbb E({\tilde D}^2)=M_1M_2$. Finally, the variance equals $2M_1M_2$
if and only if all $\nu_k=1$, that is, if and only if $\bm\Sigma={\tilde{\bm\Sigma}}$.

The sample identity follows in the same way from the sample estimating equations
$\hat{\bm\Sigma}^{\rm row}=(nM_2)^{-1}\sum_{i=1}^n\hat{\bm\Delta}_i(\hat{\bm\Sigma}^{\rm col})^{-1}\hat{\bm\Delta}_i'$,
with $\hat{\bm\Delta}_i=\bm A_i-\bar{\bm A}$.
\end{proof}

\section{Details on Random Surfaces}\label{sec:supp_preliminaries}

We consider $\mathbb{R}$-valued processes indexed by two continuous variables. Let $(\Omega, \mathcal{A}, \mathbb{P})$ be a probability space and let $\mathcal{S} \subset \mathbb{R}$ and $\mathcal{T} \subset \mathbb{R}$ be compact intervals, often interpreted as space and time, respectively. Then
\begin{equation*}
X = \{X \big( (s,t), \omega \big),\, s \in \mathcal{S},\ t \in \mathcal{T}, \ \omega \in \Omega \}: (\mathcal{S} \times \mathcal{T}) \times \Omega \to \mathbb{R}
\end{equation*}
is a scalar-valued stochastic process indexed by space and time, or \emph{random surface}. The random variables that make up $X$ share a probability space and are indexed by $\mathcal{S} \times \mathcal{T}$. At a fixed point $(s,t) \in \mathcal{S} \times \mathcal{T}$, the process defines a random variable $X(s,t)$. A fixed outcome $\omega \in \Omega$ determines a sample path $X\big( (\cdot,\cdot ), \omega\big)$, a function of $(s,t) \in \mathcal{S} \times \mathcal{T}$.

\medskip
\noindent
We view the sample paths as elements of the Hilbert space $\mathcal{H} := L^2(\mathcal{S} \times \mathcal{T})$ with inner product and norm
\begin{equation*}
\langle X,Y \rangle_{\mathcal{H}} = \int_{\mathcal S}\int_{\mathcal T} X(s,t)Y(s,t)\,\mathrm dt\,\mathrm ds, \qquad \|X\|_{\mathcal{H}} = \sqrt{\langle X,X\rangle_{\mathcal H}}, \quad \text{for } X,Y \in \mathcal{H},
\end{equation*}
respectively. We omit the subscript $\mathcal{H}$ when the space is clear from the context. For a jointly measurable pointwise version of $X$, square integrability as an $\mathcal H$-valued random element means
\[
  \mathbb E\|X\|_{\mathcal H}^2
  =\int_{\mathcal S}\int_{\mathcal T}\mathbb E\{|X(s,t)|^2\}\,\mathrm dt\,\mathrm ds<\infty .
\]
We take $X(s,t)$ to have a finite second moment at every location and assume mean-square continuity, that is, $\mathbb E|X(u,v)-X(s,t)|^2\to0$ as $(u,v)\to(s,t)$ within the domain. Under this assumption $(s,t)\mapsto\mathbb E|X(s,t)|^2$ is continuous and hence bounded on the compact domain, which also gives the displayed integrability condition.

The mean function $\mu(s,t): \mathcal{S} \times \mathcal{T} \to \mathbb{R}$ and covariance operator $\mathcal{K}: \mathcal{H} \to \mathcal{H}$ are given by
\begin{align*}
    \mu(s,t) = \mathbb{E} [X(s,t)] \quad 
    \mathcal{K}Y(s,t) = \mathbb{E}[\langle X - \mu,Y \rangle_{\mathcal{H}}\, \{X(s,t) - \mu(s,t)\}] \quad \text{for } s \in \mathcal{S}, \ t \in \mathcal{T}, \ Y \in \mathcal{H}.
\end{align*}
The covariance operator $\mathcal{K}$ is a Hilbert--Schmidt operator with kernel $\kappa: (\mathcal{S} \times \mathcal{T})\times(\mathcal{S} \times\mathcal{T}) \to \mathbb{R}$ given by
\begin{equation*}
    \kappa\{(s,t),(s',t')\} = \mathbb{E}[(X(s,t) - \mu(s,t))(X(s^{\prime},t^{\prime}) - \mu(s^{\prime},t^{\prime}))] \quad \text{for } s,s^{\prime} \in \mathcal{S}, \ t,t^{\prime} \in \mathcal{T}
\end{equation*}
The covariance operator associated with $\kappa$ is then  $\displaystyle\mathcal{K} Y(s,t)=\int_{\mathcal{T}} \int_{\mathcal{S}} \kappa\{(s,t),(s',t')\} Y(s^{\prime}, t^{\prime}) \mathrm{d} s^{\prime} \mathrm{d} t^{\prime} \quad \text{for } Y \in \mathcal{H}.$ 
Let now$(\pi_k,\eta_k), \ k \geq 1$ denote the eigenpairs of $\mathcal{K}$. They satisfy
\begin{equation}
\mathcal{K} \eta_k(s,t)=\int_{\mathcal{T}} \int_{\mathcal{S}} \kappa\{(s,t),(s',t')\} \eta_k(s^{\prime}, t^{\prime}) \mathrm{d} s^{\prime} \mathrm{d} t^{\prime}=\pi_k \eta_k(s,t), \quad k \geq 1.
\label{eq:eigendec}
\end{equation}
Mercer's theorem \citep{withers1974mercer, daw2022overview} gives eigenvalues satisfying $\sum_{k \geq 1} \pi_k < \infty$ and $\pi_k \geq 0,\, k \geq 1$, with orthonormal eigenfunctions $\{\eta_k \}_{k \geq 1}$. The kernel has the expansion
\begin{equation*}
    \kappa\{(s,t),(s',t')\} = \sum_{k \geq 1} \pi_k \eta_{k}(s,t) \eta_{k} (s^{\prime}, t^{\prime}).
\end{equation*}
The Karhunen-Loève (KL) representation \citep{daw2022overview} gives $  X(s,t) = \mu(s,t) + \sum_{k = 1}^{\infty} \beta_k \eta_k(s,t)$ with $$
\beta_k = \langle X - \mu, \eta_k \rangle_{\mathcal{H}} = \int_{\mathcal{T}} \int_{\mathcal{S}} \eta_k(s,t) (X(s,t) - \mu(s,t))  \mathrm{d}s \mathrm{d}t,
$$
where the $\beta_k$ are uncorrelated random variables with variance $\pi_k$. We write $\mathcal{RS}(\mu, \kappa)$ for an $L^2$-continuous random surface $X$ with mean $\mu$ and covariance kernel $\kappa$.

A best rank-$m$ approximation of $X$ (in the $L^2$ sense) follows from the KL expansion \eqref{eq:KHL}. Separating its first terms from the remainder gives 
$$
    X(s,t) = \mu(s,t) + \sum_{k = 1}^{\infty} \beta_k \eta_k(s,t) 
    = \mu(s,t) + \sum_{k = 1}^{m} \beta_k \eta_k(s,t) +\sum_{k = m+1}^{\infty} \beta_k \eta_k(s,t) 
    = {X^{(m)}(s,t)+R(s,t),}
$$
where $X^{(m)}(s,t) := {\mu(s,t)+}\sum_{k = 1}^{m} \beta_k \eta_k(s,t)$
is the spectral truncation in \eqref{eq:bestrkapprox}, and
$R(s,t)= \sum_{k = m+1}^{\infty} \beta_k \eta_k(s,t)$
is the residual. {By best rank-$m$ approximation we mean that $X^{(m)}$ solves} the minimization problem
\begin{equation*}
    X^{(m)} \;=\;
\operatorname{argmin}_{{Y :\, {\operatorname{rank}(\mathcal K_Y)\leq m}}}
\mathbb{E}\,\|X - Y\|_{\mathcal{H}}^{2},
\end{equation*}
{where $\mathcal K_Y$ denotes the covariance operator of the random surface $Y$.}

\section*{Statement on AI use}

During the preparation of this work, the authors used ChatGPT and Claude for proofreading, spellchecking, and for coding assistance. The authors reviewed and edited the outputs as necessary and take full responsibility for the content of the manuscript.

\bibliography{bibliography_revised}

\end{document}